\documentclass[fleqn,usenatbib]{mnras}
\usepackage{amssymb}
\usepackage{newtxtext,newtxmath}
\usepackage[T1]{fontenc}
\DeclareRobustCommand{\VAN}[3]{#2}
\let\VANthebibliography\thebibliography
\def\thebibliography{\DeclareRobustCommand{\VAN}[3]{##3}\VANthebibliography}

\usepackage{graphicx}
\usepackage{amsmath}
\usepackage{float}
\usepackage{pifont}
\usepackage{tabularx}
\usepackage{threeparttable}
\usepackage{xspace}
\usepackage{soul,xcolor}
\usepackage{float}

\makeatletter
\renewenvironment{figure}
  {\let\@makecaption\SFB@makefigurecaption
   \@float{figure}}
  {\end@float}
\makeatother

\newcommand{\orcid}[1]{\href{https://orcid.org/#1}{\includegraphics[scale=0.05]{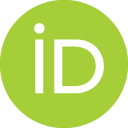}}}

\newcommand{\mr}{\mathrm}
\newcommand{\Rcrit}{\mr{R_{200c}}}
\newcommand{\Zsun}{Z_{\odot}}
\newcommand{\Msun}{\mr{M_{\odot}}}
\newcommand{\Rhalf}{\mr{r_{\star,1/2}}}

\title[VESTRAL metal enrichment]{Large-scale metal enrichment by reionization-era dwarf galaxies in the VESTRAL simulations}

\author[Akanksha Kapahtia et. al.]{Akanksha Kapahtia$^{1}$\orcid{0000-0003-0348-0065},\thanks{E-mail:akanksha.kapahtia@gmail.com}
Dylan Nelson $^{2,3}$\orcid{0000-0001-8421-5890}, 
Annalisa Pillepich$^{1}$\orcid{0000-0003-1065-9274}, 
Matthew C. Smith $^4$\orcid{0000-0002-9849-877X}, \newauthor
Ravishankar Anirudh $^{1,2}$\orcid{0000-0002-3071-3365},
Bipradeep Saha $^{1,2}$ \orcid{0000-0002-2329-7340},
Eric Rohr $^{4}$ \orcid{0000-0002-9183-5593},
Ralf S. Klessen $^{2,3}$ \orcid{0000-0002-0560-3172} \\
$^{1}$ Max-Planck-Institut für Astronomie, Königstuhl 17, D-69117 Heidelberg, Germany \\
$^{2}$ Universit\"at Heidelberg, Zentrum f\"ur Astronomie, Institut f\"{u}r Theoretische Astrophysik, Albert-Ueberle-Str. 2, D-69120 Heidelberg, Germany\\
$^{3}$ Universität Heidelberg, Interdisziplinäres Zentrum für Wissenschaftliches Rechnen, INF 205, 69120 Heidelberg\\
$^{4}$ Max-Planck-Institut für Astrophysik, Karl-Schwarzschild-Str. 1, D-85748 Garching, Germany \\
}
\date{}
\pubyear{2026}

\begin{document}
\label{firstpage}
\pagerange{\pageref{firstpage}--\pageref{lastpage}}
\maketitle

\begin{abstract}
Feedback-driven galactic outflows from early galaxies are thought to enrich the intergalactic medium (IGM) at high redshift. We study the spatial extent and efficiency of metal enrichment by low-mass reionization-era galaxies on large scales, i.e. significantly beyond their own dark matter haloes. We use the new VESTRAL simulations, which explicitly model the multiphase interstellar medium, as well as individual stars and their supernova explosions down to $z=5.5$. Within just a few tens of Myr after their first stars form, galaxies with stellar masses $10^{5.5-8}\,\Msun$ at $z=5.5$ enrich the IGM gas to metallicities of $10^{-3}-10^{-2} \,\Zsun$ (or even larger), out to $5\times\Rcrit$ (up to $100$\,kpc at $z=5.5$). A Lagrangian analysis of metal flows reveals the high-redshift, large-scale baryon cycle, where some enriched, halo-escaping outflows recycle and return to the galaxy, while most of this gas becomes unbound and escapes. Potentially observable amounts of O, C, Fe, Mg and Si extend to $5 \times\Rcrit$, with solar-normalized abundances reaching as high as 1 per cent, i.e. $\rm{[O/H]} \sim -2$ . Energetically unbound, metal-rich gas is predominantly in the warm-hot or hot phase ($T \gtrsim 10^{4.5}\,\rm{K}$), even though the hot phase contains only a small fraction of the total mass. Our results suggest that supernova explosions in early low-mass galaxies are effective at enriching significant volumes of their near-field IGM.
\end{abstract}



\section{Introduction}\label{Sec:Intro}

The galactic baryon and metal cycles involve continuous gas exchange between the intergalactic medium (IGM), the circumgalactic medium (CGM), and the interstellar medium (ISM) of galaxies \citep[see][for reviews]{Tumlinson2017,Peroux2020}. Gas accretes from the IGM and fuels star formation, while stellar evolution enriches the ISM. Enriched gas is gradually incorporated into new stars as well as expelled into the CGM and IGM. It can then cool, mix, and possibly re-accrete, thereby sustaining galaxy evolution, or it may become unbound and remain in the IGM. As metals strongly influence the cooling efficiency of gas \citep[e.g.][]{Gnat2007,Wiersma2009}, their distribution plays a crucial role in all scales during this baryon cycle. In particular, the spatial extent of metal enrichment around a galaxy provides a measure of how far galactic feedback influences the surrounding gas \citep{Angelinelli2022,Ayromlou2023,Khrykin2024}. 

At high redshift, the first generation of stars in the Universe are thought to form from primordial gas within the first few hundred million years after the Big Bang \citep[e.g.][]{Bromm2004, Klessen2023}. These nearly metal-free Population III (Pop III) stars likely drove the earliest episodes of cosmic metal enrichment \citep[see][for a review]{Karlsson2013} by dispersing heavy elements into their surrounding IGM through pair-instability or core-collapse supernovae \citep[e.g.][]{Bromm2003, Yoshida2004,Wang2012, Chiaki2018, Jaacks2018,Kirihara2020,Saha2026, Citro2026}. Even a single generation of Pop III stars may have been sufficient to trigger the transition to Population II (Pop II) star formation \citep[e.g.][]{ Greif2010, Wise2012,Jeon2014, Abe2021,Chen2024,Mead2025, Zhu2026}. The subsequent evolution of cosmic metal enrichment was increasingly shaped by Pop II stars in the first generations of galaxies \citep[e.g.][]{ Ritter2012, Muratov2013b, Muratov2013, Bosman2026}.

These early galaxies have recently become observationally accessible with the James Webb Space Telescope (JWST), opening a new window into their formation and evolution \citep[e.g.][]{JWST,Adamo2025,Cullen2025,Matthee2025,Nakajima2026}. Feedback from early stellar populations plays a crucial role in shaping the physical state of the IGM during the first billion years of cosmic history. Their ionizing radiation escapes from galaxies and contributes to the Epoch of Reionization \citep[EoR;][]{Loeb2001,Choudhury2022}. Simultaneously, galactic feedback from stars and AGN can transport metals from dense star-forming regions into the diffuse IGM \citep{Shapiro1994, Dayal2018, Ferrara2000, Finlator2015}. 

Observations of metal absorption lines from species such as OI, CII, MgII, SiII, FeII, CIV, and SiIV along quasar sightlines at high-redshift \citep{Furlanetto2003} suggest that metals were already present well beyond the extents of individual galaxies, reaching into the surrounding CGM and IGM \citep[e.g.][]{Cai2017,Fei2026,YZhu2026,Sebastian2026}. This is broadly consistent with metal distribution in cosmological simulations of galaxy formation, some of which predict that a large fraction of cosmic metals after EoR are found in the warm-hot phase of the low-density IGM \citep[e.g.][]{Cen2011,Pallottini2014,Artale2022}.

Early enrichment of the IGM on large scales has been attributed to galactic outflows driven by the energy that supernova explosions inject into the ISM. Semi-analytic models show that winds from low-mass galaxies at high redshift can carry metals into a substantial fraction of the IGM volume \citep{Nath1997,Madau2001}, and this picture also holds at $z \gtrsim 6$ \citep{Yamaguchi23}. Cosmological hydrodynamical simulations follow this process directly \citep{Scannapieco2006}, and show how winds heat the IGM and affect the Ly$\alpha$ forest \citep{Cen2001,Theuns2002} as well as metal-line absorbers near the epoch of reionization \citep{Oppenheimer2009}. Galactic-scale outflows have also recently been observed in galaxies during the EoR \citep[e.g.][]{Pizzati2023,Carniani2024,Cooper2025,Algera2026,DePalma2026}. The strength and thermal structure of these outflows depend on galaxy mass, redshift, and star formation activity, with gas ejection generally more efficient in low-mass galaxies and during bursts of star formation. Although a large fraction of wind material may escape the halo, a substantial amount could also enrich the CGM, depending on halo mass \citep{Dubois2008,Miranda2026}. Outflows can subsequently cool and recycle into galaxies \citep{Oppenheimer2006}, linking galactic winds to the evolution of galaxy gas and metal reservoirs \citep{Muratov2015,Muratov2017,Pandya2021}. However, some other studies have argued that supernovae played only a sub-dominant role in enriching the IGM during cosmic dawn \citep[e.g.][]{Gnedin1998,Ferrara2000}. 

Semi-analytical models and numerical simulations suggest that outflows from low-mass galaxies make an important contribution to the enrichment of the diffuse IGM observed at $z \gtrsim 3$, with lower overdensity gas generally enriched earlier by lower-mass systems. Galaxies with stellar masses $M_\star \lesssim 10^9\,M_\odot$ are identified as major contributors \citep{Wiersma2010}, while reproducing the observed extent of enrichment requires sources in haloes with $M_{\rm halo} < 10^{10}\,M_\odot$ \citep{Booth2012}. Early enrichment scenarios further suggest that some of these metals were expelled during the epoch of reionization \citep{Porciani2005}. This is also consistent with recent observations, suggesting that the number density of intervening metal absorbers in quasar sightlines at $z \sim 6$ cannot be fully accounted for by bright galaxies associated with these absorbers, but may instead require a substantial contribution from undetected, faint, low-stellar-mass galaxies at these redshifts \cite[e.g.][]{Cai2017,Piscitelli2026,Higginson2026,DePalma2026}.
  
In this paper, we investigate large-scale metal enrichment around low-mass galaxies during the epoch of reionization using the newly developed VESTRAL suite of high-resolution, galaxy formation simulations. By combining a star-by-star treatment of the ISM with individually resolved supernova explosions, these simulations enable us to examine how supernovae in early low-mass galaxies enrich the surrounding intergalactic medium. We investigate how efficiently galaxies transport metals beyond their haloes, how far the resulting enrichment extends, and how long it persists at scales beyond the halo. The rest of this paper is organized as follows. In Section~\ref{Sec:Methods} we give a brief overview of the VESTRAL simulations, the physical model, and our analysis methodology. In Section~\ref{Sec:Results} we present the results of our analysis, while Section~\ref{Sec:Conclusions} summarizes and concludes.


\section{Methods}
\label{Sec:Methods}

\subsection{The VESTRAL Simulations}

VESTRAL is a suite of ultra-high-resolution cosmological zoom-in simulations of galaxies during the epoch of reionization \citep[$z \gtrsim 5.5$;][]{nelson27a}. The current sample consists of tens of galaxies in the stellar mass range of $10^4-10^{9} \Msun$ at $z=5.5$, simulated at a baryon mass resolution of $3-24~\Msun$ and a maximum spatial resolution in the star-forming gas of $\lesssim 0.1 - 1$ parsec. 

VESTRAL uses the moving-mesh code AREPO to solve the coupled equations of self-gravity and hydrodynamics in an expanding Universe, based on a moving, unstructured Voronoi mesh \citep{Springel2010}. The initial conditions for the zoom-in simulations are based on target haloes selected at $z=5.5$ from the TNG50 simulation \citep{Pillepich-TNG50, Nelson-TNG50}. These were randomly selected in the mass range of $10^8-10^{10.5} \Msun$ at $z=5.5$, subject to the isolation criterion that there is no neighboring halo with a mass greater than its mass within $1~\mr{cMpc~h^{-1}}$ at $z=5.5$. The star formation, stellar evolution, and stellar feedback physics in VESTRAL is based on the Imladris model \citep{smith26}. In addition, we include updates related to the cooling and chemistry due to redshift dependent UVB, as well as supermassive blackhole formation, accretion, mergers, and feedback physics \citep{nelson27a}. We briefly summarize key model aspects below, focusing on those most relevant to metal enrichment.

\subsubsection{Gas physics and star formation} 

The simulation models gas cooling and chemistry using the GRACKLE chemistry and cooling library \citep{smith17}, which explicitly evolves the non-equilibrium primordial chemistry of hydrogen, helium, and molecular hydrogen, while metal-line cooling is incorporated through precomputed CLOUDY tables assuming ionization equilibrium in a spatially homogeneous, evolving UV-background and an approximate local treatment of radiation around individual stars. This allows the gas to cool down to the CMB temperature limit, without any imposed temperature floor, while supernova (SN) heating can raise it to $T \gtrsim 10^{7-8}$\,K \citep{saha27}. There is no explicit PopIII enrichment model. Instead, we apply a uniform initial metallicity floor of $Z=10^{-4}\,\Zsun$, with relative elemental abundances from \citet{Asplund2021}.

Star-formation is based on a Jeans mass based criterion, where a gas cell becomes star-forming if its local (per-cell) Jeans mass is less than 8 times its mass. Once the criterion is fulfilled, gas forms stars with a 100 per cent efficiency per free fall time, with a star formation rate (SFR$=\rho/t_{\mr{ff}}$). Star formation then proceeds stochastically with gas of given SFR converted into collisionless stellar particles, where each star is explicitly sampled from a \citet{Kroupa2001} initial stellar mass function with stellar masses sampled in the range $0.08-150~\Msun$. Due to this explicit IMF sampling, the number, masses, and lifetimes of massive stars are individually represented. At our two higher resolution levels, stars more massive than 5\,$\Msun$ (L15) or 3\,$\Msun$ (L16) are represented by individual particles. Less massive stars are still uniquely tracked with per-star evolution and feedback, but are combined into stellar population particles \citep[see][]{smith26}.

{\renewcommand{\arraystretch}{1.2}
\begin{table}
  \centering
  \caption{Sample of VESTRAL simulated galaxies analysed in this work. The Halo ID denotes each zoom-in simulation; for each, we focus on the central, i.e. main, galaxy of the target halo. We consider only simulations at the two highest resolution levels available, L15 and L16 (see text). For each galaxy, we list the halo mass $M_{\rm 200c}$, the stellar mass $M_\star$ within twice the stellar half-mass radius, the halo virial radius $R_{\rm 200c}$, and the stellar half-mass radius $r_{1/2,\star}$, all at $z=5.5$.}
  \label{tab:halo_properties}
  \begin{tabular}{@{}lcccc@{}}
    \hline
    \hline
    Halo ID & $M_{\mathrm{halo}}$ & $M_\star$ & $R_{\rm 200c}$ & $r_{1/2,\star}$ \\
            & $[\log(\mathrm{M}_\odot)]$ & $[\log(\mathrm{M}_\odot)]$ & $\mathrm{[kpc]}$ & $\mathrm{[pc]}$ \\
    \hline
    h15581 (L15)   & 9.6 & 7.2 & 7.5 & 35  \\
    h23908 (L15)   & 9.6 & 7.9 & 7.2 & 139 \\
    h31619 (L15)   & 9.1 & 7.1 & 4.9 & 4.7 \\
    h73172 (L15)   & 9.1 & 7.7 & 5.1 & 5.5 \\
    h219612 (L16)  & 8.7 & 6.7 & 3.8 & 114 \\
    h311384 (L16)  & 8.6 & 6.4 & 3.4 & 2.4 \\
    h446076 (L16)  & 8.2 & 5.4 & 2.5 & 114 \\
    h539722 (L16)  & 8.3 & 5.6 & 3.0 & 2.4 \\
    \hline
  \end{tabular}
  \label{Table:galaxies}
\end{table}
}

\subsubsection{Stellar feedback and metal enrichment}

Stellar evolution is modeled using non-rotating PARSEC v2 tracks \citep{Costa2025}, which provide stellar lifetimes, evolutionary properties, and end-of-life fates as functions of Zero Age Main Sequence (ZAMS) mass and metallicity.
 
Radiative feedback is calculated using various stellar spectral libraries, providing ionizing, Lyman–Werner, and FUV luminosities \citep[see][]{smith26}. At the end of life of each star, its mass and metals are returned instantaneously, from core-collapse, pulsational pair instability and pair instability SNe (CCSNe, PPISNe, PISNe), SN Ia, and from winds from both massive and AGB stars. Stellar mass and metal return are determined from mass-dependent yield tables, tracking 27 chemical elements: H, He, C, N, O, F, Ne, Na, Mg, Al, Si, P, S, Cl, Ar, K, Ca, Sc, Ti, V, Cr, Mn, Fe, Co, Ni, Cu, Zn and a Z$_\mathrm{other}$ tracking all other metals. Ejecta are deposited into their parent and immediate neighboring gas cells.

Stars with mass $\sim 8 - 24 \Msun$ explode individually as core-collapse SNe, while more massive stars can explode as PPISNe/PISNe \citep[dependent on metallicity, as in][]{Costa2025}; each deposits mass, metals and an energy of $10^{51}$\,erg into their surrounding medium. Energy is deposited via a hybrid thermal-momentum scheme depending upon whether or not the Sedov-Taylor (ST) phase is resolved. If the ST phase is resolved \citep[which is true for vast majority in our high resolution runs;][]{saha27}, then purely thermal energy is injected to the parent gas cell. If unresolved, the parent cell receives a fraction of the energy as thermal energy, while the rest is deposited in its neighbors as thermal energy and radial momentum. Type Ia supernovae are included, adopting the power law delay time distribution from \citet{Maoz2017}, with a time to first SNe of 44~Myr. We assume each SN Ia returns identical yields, using the W7 model \citep{Nomoto1984,Thielemann1986} as given in \citet{Mori2018}, for a total of $1.375\,\Msun$ of ejecta per SN. These inject feedback in the same manner as the CCSNe, PPISNe and PISNe. Massive stars and AGB stars also inject mass, metals, momentum, and thermal energy into neighboring gas cells in winds. 

Most relevant for this work, the metal yields from CCSNe, PPISNe and PISNe, as well as wind yields for massive stars, are those compiled by \citet{Costa2025}, supplemented by results from \citet{Goswami2021}, together with \citet{Ritter2018} results for AGB wind yields \citep[see][for details]{smith26}.

 \subsection{Definitions and galaxy sample}

\begin{figure*}
  \centering
  \includegraphics[width=1.0\textwidth]{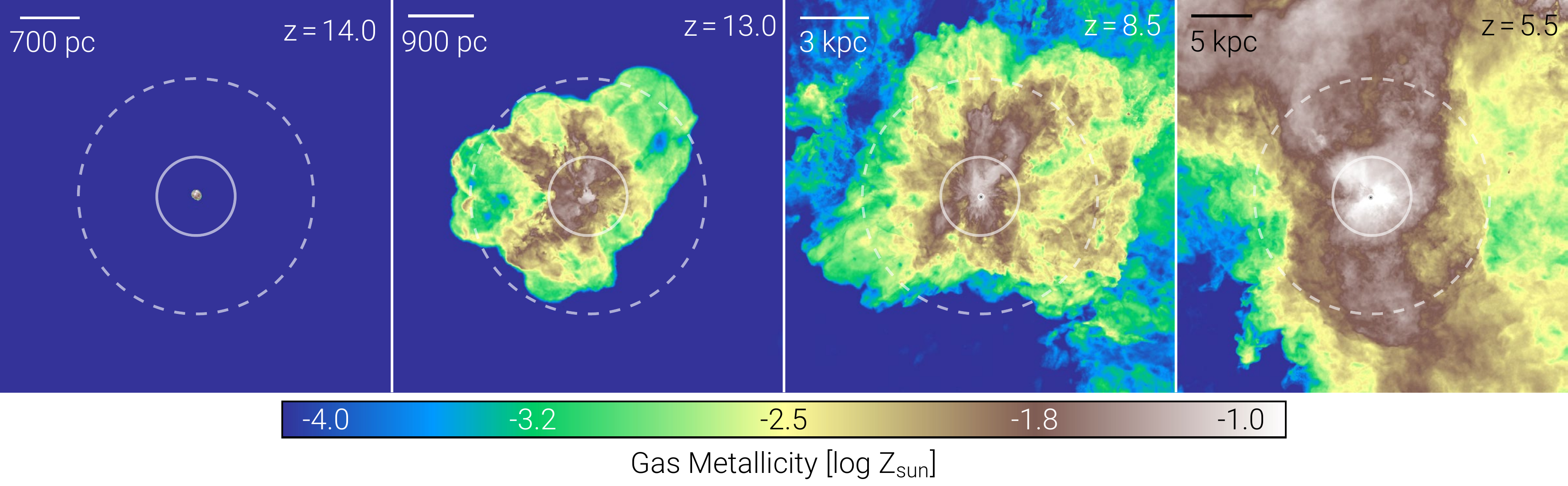}
  \vspace{-1em}
  \caption{\textbf{Time evolution of the spatial distribution of the gas-phase metals around an example VESTRAL galaxy}. The four panels show the mean gas-phase metallicity maps at redshifts $z = 14, 13, 8.5,$ and $5.5$, within a cube of side length $10\times\Rcrit$. The inner solid and outer dashed circles mark $\Rcrit$ and $3\times\Rcrit$, respectively. Since $\Rcrit$ evolves with redshift, the physical extent of the field of view increases with time, from left to right. The galaxy considered here is h311384, which undergoes a first starburst at $z=14.1$. Immediately after, metal enrichment from the central galaxy remains confined to a small region within $\Rcrit$. By $z = 13$, however, the enriched gas extends already well beyond $\Rcrit$ and reaches $\sim 3\times\Rcrit$ at a level of $\sim 10^{-3}\,\Zsun$, albeit only in certain directions. Enrichment progressively spreads outward, approaching $5\times\Rcrit$ by $z \sim 8.5$ and eventually reaching significant metallicities across much of the field of view by $z = 5.5$, when it is $\sim 30$\,kpc across.}
  \label{Fig:visual_ex}
\end{figure*}

We identify dark matter haloes using the friends-of-friends algorithm \citep{Davis1985}. Thereafter, gravitationally bound objects i.e. subhaloes are identified using Subfind \citep{Springel2001}. Subhaloes are tracked in time using SubLink merger trees \citep{Rodriguez2015}. In VESTRAL, there are $\sim 400$ snapshots available from $z=20$ to $z=5.5$ at a time separation of $1-4$ Myr. 

The VESTRAL suite includes 11 zoom-in simulations and in this work, we analyse those currently available at $z=5.5$ at the L15 or L16 resolution levels, corresponding to baryonic mass resolutions of $24$ and $3~\Msun$, respectively \citep[see][]{nelson27a}, using for each the highest resolution available. This gives eight target haloes,\footnote{The two, more massive, haloes of the VESTRAL suite currently reach $z=5.5$ only at the coarser L14 level, and are not considered here. We also exclude h844537, as it forms its stars in a single brief episode at $z\sim8$.} and Table~\ref{Table:galaxies} describes this sample, including the basic physical properties of their main galaxies at $z=5.5$.

Throughout this paper, we centre our analysis on the central galaxy of the target halo of each zoom-in simulation at $z=5.5$, and on its main progenitor at earlier times. The surrounding gas we analyse may, however, also have been enriched by other galaxies, e.g. satellites and galaxies that have since merged with it. However, for most of the galaxies and at the scales analyzed around them, the central galaxy dominates the metal budget. To track galaxies over time, we follow the main (most-massive) progenitor branch with the merger trees. We interchangeably refer to this main progenitor branch galaxy as the `main' or `central' galaxy. 

Where appropriate, distances are relative to the center of the main galaxy, and $\Rcrit$ is used to normalize distances by the size scale of the halo. This is equal to the radius of a sphere centered on the main galaxy, within which the total enclosed mass density is $200$ times the critical density of the Universe at a given epoch. The mass of the galaxy ($M_{\star}$) is taken to be the total stellar-mass inside twice the stellar half-mass radius ($r_{1/2, \star}$). All lengths are quoted in physical (i.e. proper) units unless otherwise noted.

Finally, by metallicity (Z) we always refer to the gas-phase metallicity, defined as the ratio of the total mass of all elements heavier than He to the total mass. This metallicity is normalized by the solar value of $\Zsun= 0.0139$ \citep{Asplund2021}. 

Some of our analysis (specifically in Section~\ref{Sec:tracer}) is based on explicitly following the gas motions. In order to do so, we use Lagrangian particle tracers \citep{genel13,nelson13}. These tracers follow the motion of gas through the simulation, allowing us to reconstruct flow trajectory and track changes in its physical properties over time. In VESTRAL, each gas cell initially hosts a single tracer particle. These tracers later sample the mass flow through Monte Carlo transfers to other gas cells, star particles, or black hole particles.

\subsection{Gas selection and low-resolution contamination} \label{sec:Contam}

VESTRAL is a suite of cosmological zoom-in simulations; this means that the initial conditions are generated such that a Lagrangian region encompassing the region of interest (i.e. the target halo) is held at a fiducial high resolution, while resolution degrades at larger distances \citep[see][]{nelson27a}. This is particularly relevant to this work, as we study gas at relatively large distances from the central galaxy. In the initial conditions, the high-resolution zoom-in region can be tagged by a passive scalar that is subsequently advected with the flow. At later times, the ratio of tagged mass to total gas mass in each cell gives the fraction of its gas that originated in the original zoom-in region while the rest is contaminated. In VESTRAL, all gas-cells with more than $50$ per cent contamination from low-resolution regions do not explicitly model the cooling/heating and chemistry (\ref{app:Contam}). We therefore restrict all our analysis to high-resolution gas cells, with less than $50$ per cent contamination by mass. Low resolution cells are completely excluded from all measurements. All VESTRAL target haloes are free from low resolution gas out to at least $2R_{200\mathrm{c}}$ at $z = 5.5$ (and much further at higher redshift; Appendix~\ref{app:Contam}). We can (and do) study high resolution gas to even larger distances; this comes with the caveat that the high resolution Lagrangian region is not a perfect sphere about the galaxy, particularly at late times ($z \sim 5.5$). On some plots, therefore, we indicate the distance to the nearest low resolution cell. This does not mean the properties measured beyond this distance are unreliable. Rather, the volume used for this analysis becomes aspherical. For example, when we compute a radial profile beyond this distance, we are no longer averaging over all directions. As the shape of the high resolution Lagrangian region is intrinsically linked to the large-scale structure, this may impose some level of bias. Appendix~\ref{app:Contam} provides additional details and a visual example of our Lagrangian region shapes.


\section{Results}
\label{Sec:Results}

The galaxies in VESTRAL reside on a well-defined gas-phase mass-metallicity relation (MZR) in the ballpark of observations, with little significant evolution in the redshift range $z=5.5-10$. In addition, the metallicities show significant scatter at a given stellar mass \citep[Figure~10 of][]{nelson27a} indicating diversity in enrichment across VESTRAL galaxies. Our question is: how far beyond the galaxy itself do these metals extend, and how is this extended large-scale enrichment related to the galactic properties?

\subsection{Metals out to large galactocentric distances}

Figure~\ref{Fig:visual_ex} illustrates the evolution of the large-scale metal enrichment around a representative VESTRAL galaxy, h311384. This system undergoes a first starburst at $z = 14.1$ and reaches a stellar mass of $\sim 10^6\,\Msun$ by $z = 5.5$ (Table~\ref{Table:galaxies}). Throughout this work, we often use this galaxy as a representative example. Here, the four panels show the mean mass-weighted gas-phase metallicity projected within a cube of side length $10\times\Rcrit$, centered on the galaxy, at different redshifts. As $\Rcrit$ evolves with redshift, the corresponding spatial extent of the images also changes, as indicated. Immediately following the first star formation event, highly enriched gas is confined to a relatively small region within the halo. By $z \sim 13$, however, gas enriched to metallicities of approximately $0.01\,\Zsun$ begins to extend beyond $\Rcrit$. This enrichment subsequently propagates to larger galactocentric distances, reaching well beyond $3\times\Rcrit$ by $z = 8.5$ and extending farther into the surrounding medium by $z = 5.5$, where all gas inside the halo is enriched to metallicities greater than $0.01\,\Zsun$.
  
\begin{figure*}
  \centering
  \includegraphics[width=1.0\textwidth]{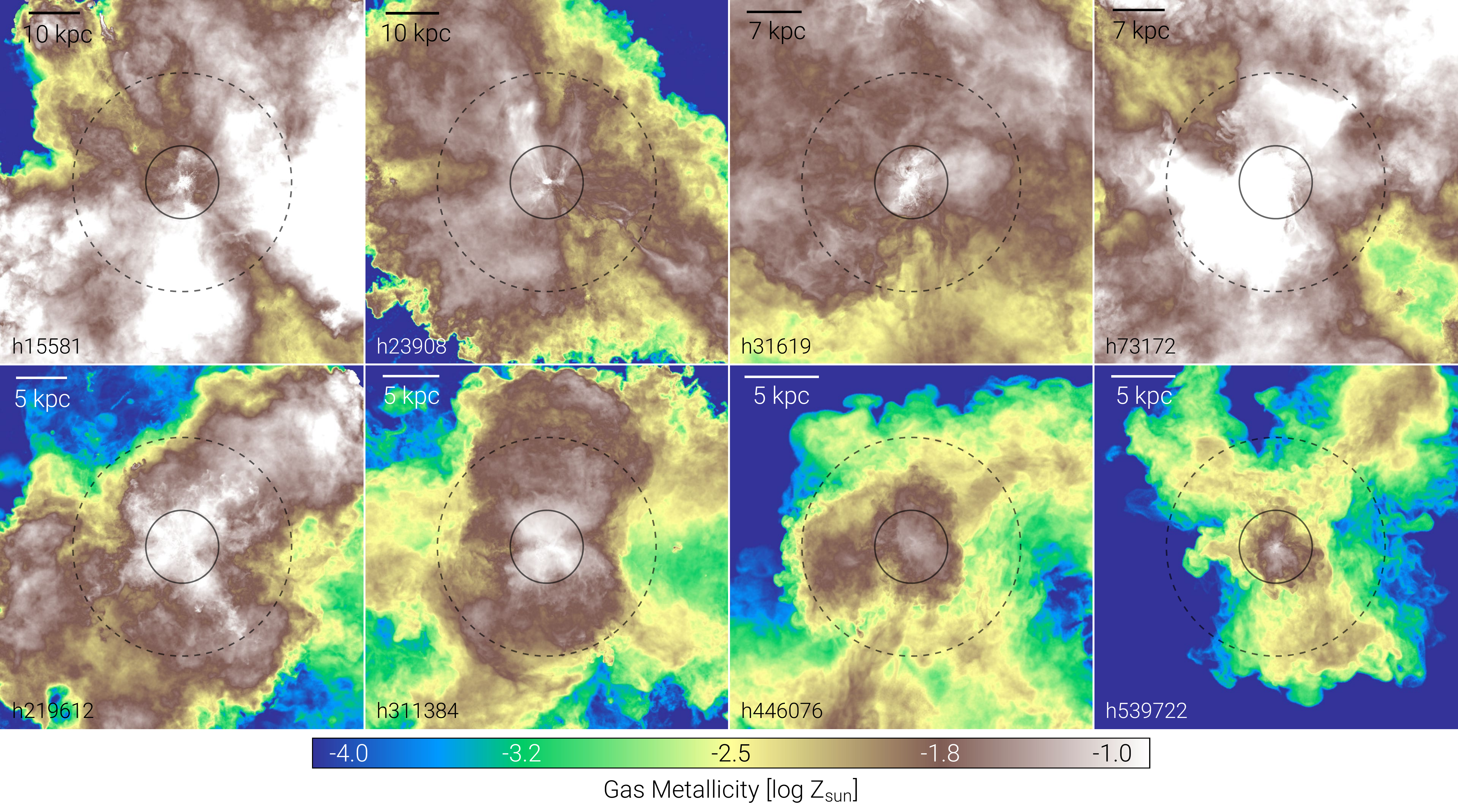}
  \vspace{-1em}
  \caption{\textbf{Gas-phase metallicity distribution around our VESTRAL haloes at $z = 5.5$}. Metallicities are shown as mass-weighted mean projections within cubic regions of side length $10\times\Rcrit$. Systems are ordered in decreasing mass, from the more massive haloes (top left) to the less massive (lower right). Substantial large-scale metal enrichment is common. Regions with typical metallicities of $0.01$–$0.1\,\Zsun$ extend to distances of $5\times\Rcrit$ or even beyond.}
  \label{Fig:visual_all}
\end{figure*}

Figure $\ref{Fig:visual_all}$ similarly visualizes the large-scale metallicity distribution around all the VESTRAL haloes considered in this work, from the most massive (top left) to the least massive haloes (bottom right). All are shown at $z=5.5$. The metallicity, predominantly coming from the central main galaxy, reaches levels of $0.01-0.001\, \Zsun$ at radii up to $3\times\Rcrit$ and sometimes even higher (e.g. h73171) by $z=5.5$. It is interesting to note that at $z=5.5$, three of the target galaxies have $\mathrm{SFR}_{100} \sim 0$ (not shown, see Table~\ref{tab:halo_properties}), yet in some of these systems, gas with $Z \gtrsim 0.01\ \Zsun$ extends well beyond $\Rcrit$. This already suggests that the metals found on large scales at $z=5.5$ are not necessarily the outcome of ongoing star formation: rather, they are expected to accumulate over time, and to have been ejected, at least in part, during earlier episodes of star formation and SN activity. Overall, metallicity decreases monotonically with increasing galactocentric distances.

\begin{figure*}
  \includegraphics[width=0.33\textwidth]{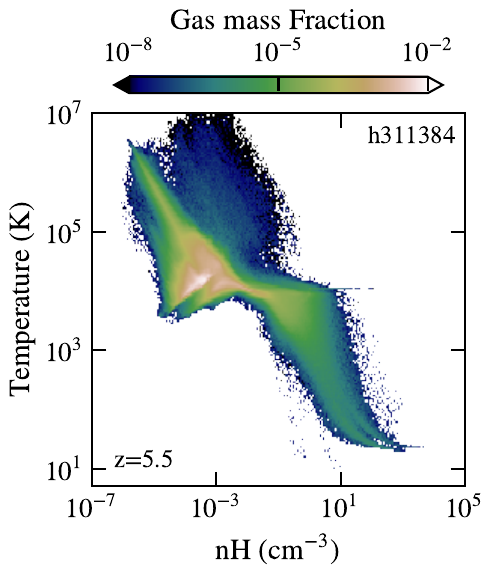}
  \includegraphics[width=0.33\textwidth]{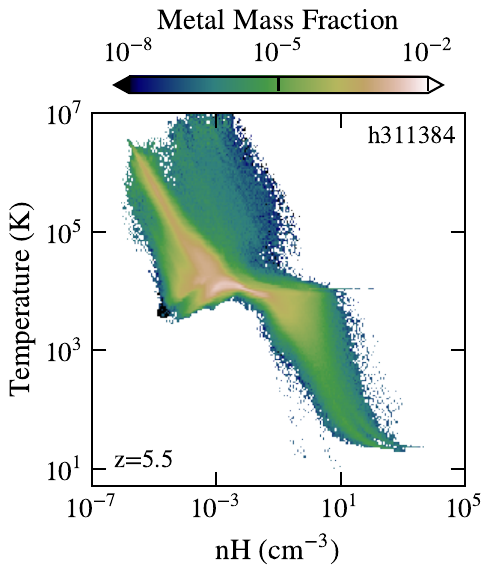}
  \includegraphics[width=0.33\textwidth]{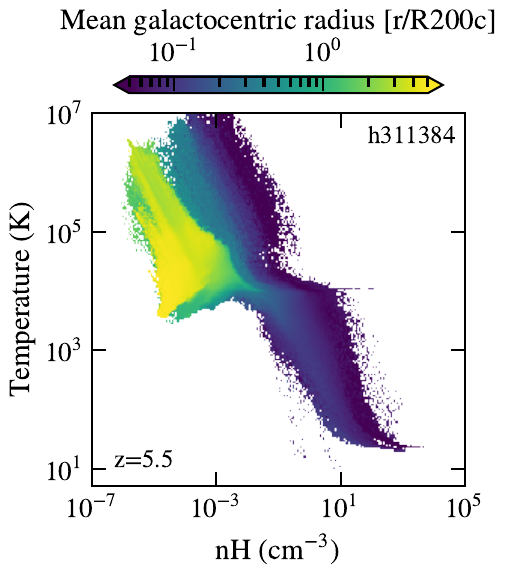}
  \caption{\textbf{Distribution of metals in the temperature–density phase space for an example VESTRAL galaxy}. The panels show two-dimensional distributions of gas in the temperature–density phase space, for all gas within a radius of $5 \times\Rcrit$ around h311384 at $z=5.5$. The left and middle panels show the relative distribution of total gas mass and metal mass, respectively, while the right panel gives the mean galactocentric distance of the gas in the corresponding bins. At galactocentric distances of $1 \leq r/\Rcrit \leq 5$, most metals reside in the warm-hot ($T = 10^3$–$10^{4.5}\,\mathrm{K}$) and hot ($T > 10^{4.5}\,\mathrm{K}$) gas phases. In contrast, the warm ($T = 300$–$10^3\,\mathrm{K}$) and cold ($T < 300\,\mathrm{K}$) gas phases at these radii remain largely metal-poor.}
  \label{Fig:phase_space_ex}
\end{figure*}

To connect gas and metals to different physical states of the gas, Figure~\ref{Fig:phase_space_ex} presents the two-dimensional temperature–density phase space distribution of all gas within $5\times\Rcrit$ of h311384 at $z=5.5$. We color by the gas mass fraction (left), metal mass fraction (middle), and mean galactocentric radius (right). Overall, the distribution of metals does not trace the distribution of mass, rather, metallicity depends on phase. Although regions containing the highest gas mass fractions also have the highest metal mass fractions, this correspondence does not hold throughout the phase space. In particular, the hot ($T > 10^{4.5}\,\mathrm{K}$) gas phase contains relatively little mass, but that mass has high metal mass fractions.

Combining the distributions in the middle panel with the mean galactocentric radii shown in the rightmost panel reveals that, at galactocentric radii beyond $\Rcrit$, metals predominantly reside in the warm-hot ($10^3<T<10^{4.5}$) and hot diffuse gas phases. The hot, diffuse gas within $\Rcrit$ also contains a substantial fraction of the metals, associated with metal-enriched outflows driven by recent supernova explosions \citep[see also][]{smith27}.

\subsection{The radial extent of metals around galaxies}
\label{sec:radialextent}

\begin{figure*}
  \includegraphics[width=0.49\textwidth]{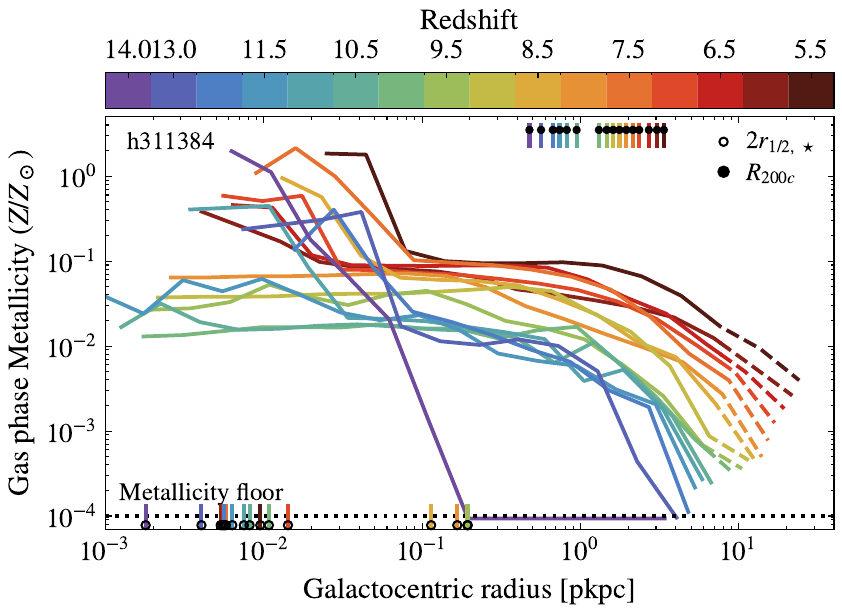}
  \includegraphics[width=0.49\textwidth]{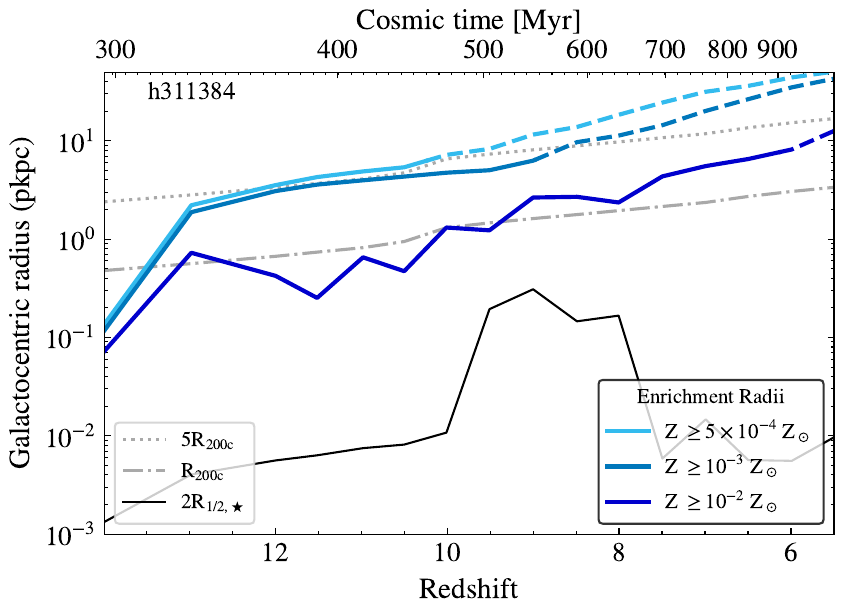}
  \caption{\textbf{Redshift evolution of the spatial extent of the metal enrichment of an example VESTRAL galaxy (h311384).} \textit{Left:} radial profiles of gas-phase metallicity, at distinct redshifts from $z=14$ to $z=5.5$. The lower and upper markers show the galactocentric distance corresponding to twice the stellar half mass radii and virial radii of this halo, respectively, at the selected redshifts.
  \textit{Right:} For three different values of metallicity, we show the maximum distance from the main galaxy out to which the mass-weighted mean radial profile of gas-phase metallicity exceeds this value. These enrichment radii represent the spatial scale of metal distribution. For reference, we also include the galaxy stellar size (solid grey), halo virial radius (dashed-dotted grey), and five times the virial radius (dotted grey). 
  In both panels, the lines become dashed beyond the distance where the high resolution region analysed become aspherical (see text). This relatively small galaxy, with $M_\star \sim 10^6\,\rm{M}_\odot$ at $z=5.5$ resides in a halo with a corresponding $R_{\rm 200c} \simeq 3$\,kpc by $z=5.5$. Metals produced in the initial burst of star formation at $z \sim 14$ are initially confined to the galaxy, but rapidly escape to halo scales before reaching the local IGM. The extent of the region enriched to appreciable metallicity then progressively expands as metal rich outflows carry material out to large distances.}
  \label{fig:metal_pr}
\end{figure*}

We quantify the metal distribution around galaxies by measuring the radial gas-phase mass-weighted mean metallicity profiles. Figure~\ref{fig:metal_pr} shows the resulting radial profiles of metallicity for an example galaxy, as a function of time. The left panel includes profiles at selected redshifts between $z=14$ to $z=5.5$. The colored markers at the top and bottom give the evolving values of $\Rcrit$ and $2r_{1/2, \star}$, respectively. The former are of order $\sim 1$\,kpc, while the latter are roughly one hundred times smaller.

At the time its first stars form, this galaxy is particularly compact, with a stellar half mass radius of just a few pc, and it exhibits very high metallicities at its center, likely driven by highly efficient star formation \citep[e.g.][]{Sun2026}. At subsequent star formation events, the profile is sometimes steep in the inner regions of the halo and almost always flat between $0.1-1$ kpc. The slope may reflect either of two competing effects: enrichment efficiency from star forming bursts and turbulence, and/or merger driven mixing of metals inside the halo \citep[e.g.][]{Garcia2023,Garcia2025,Garcia2026, Koller2026}. It may also trace the shape of the enclosed mass profile around the galaxy, since this sets the effective dilution of the metals. A look at the small-scale  metallicity structure of VESTRAL galaxies, including metallicity gradients within the galaxies, is a topic for future work. In any case, these metals, produced in the innermost regions of galaxies, are progressively redistributed to larger and larger distances, as we now quantify.

The profiles show that, around $\Rcrit$, the metallicity begins to appreciably decrease with radius, at all redshifts. However, as time progresses, the level of enrichment at fixed galactocentric distance continually increases. Within the halo, as well as at any given galactocentric radius beyond $\Rcrit$, the metallicity on average increases with decreasing redshift. We change from solid to dashed lines to indicate the distance when our Lagrangian zoom regions become aspherical (Section~\ref{sec:Contam}). This marks the distance to the closest low-resolution gas cell, beyond which our measurements of metal enrichment are no longer spherical averages (Appendix~\ref{app:Contam}). This could introduce a bias. However, as we show below, a test simulation with a much larger Lagrangian extent shows that the impact is likely to be small.

The redshift evolution of the enrichment extent is more apparent in the right panel of Figure \ref{fig:metal_pr}, which shows the \textit{enrichment radii} corresponding to different metallicity thresholds at the same selected redshifts. These enrichment radii are defined as the maximum radius at which the metallicity profile exceeds a given metallicity value. The chosen thresholds are $10^{-2}\,\Zsun$, $10^{-3}\,\Zsun$, and $5 \times 10^{-4}\,\Zsun$, represented by dark to light blue, respectively. The grey dashed and dash-dotted lines indicate the galactocentric radii corresponding to $\Rcrit$ and $5\times\Rcrit$, respectively, while the black line marks the radius corresponding to $2\times\Rhalf$, as a proxy for the extent of the sites of metal production.

Within just a few tens of Myr of the first star formation event, metal-enriched gas extends to distances three orders of magnitude larger than their production sites, i.e. than the size of the galaxy. At these distances, gas becomes enriched to average metallicities exceeding $10^{-2} \Zsun$. After $\sim 200$\,Myr, this level of enrichment extends beyond $\Rcrit$. More generally, within $\sim 50$\,Myr of the first stars, gas within $5\times\Rcrit$ reaches metallicities exceeding $10^{-3}\, \Zsun$, whereas the enrichment radius corresponding to metallicities above $5 \times 10^{-4}\, \Zsun$ extends to only a few kiloparsecs further than this, indicating a steep decline in metallicity with distance.

These enrichment radii increase steadily over time, eventually extending to a few times the virial radius, and show little response to fluctuations in star formation or outflow activity from the galaxy, in contrast to the radii associated with the $10^{-2}\, \Zsun$ threshold, particularly at earlier redshifts. This shows that the IGM can be enriched by metals up to a level of $10^{-2}-10^{-3}\,\Zsun$, and sustained at this value (i.e. not recycling back on to the galaxy on short time-scales), within only 50\,Myr after the first stars form. Large-scale patches of enriched IGM are thus established already during cosmic dawn.

\begin{figure*}
  \includegraphics[width=0.49\textwidth]{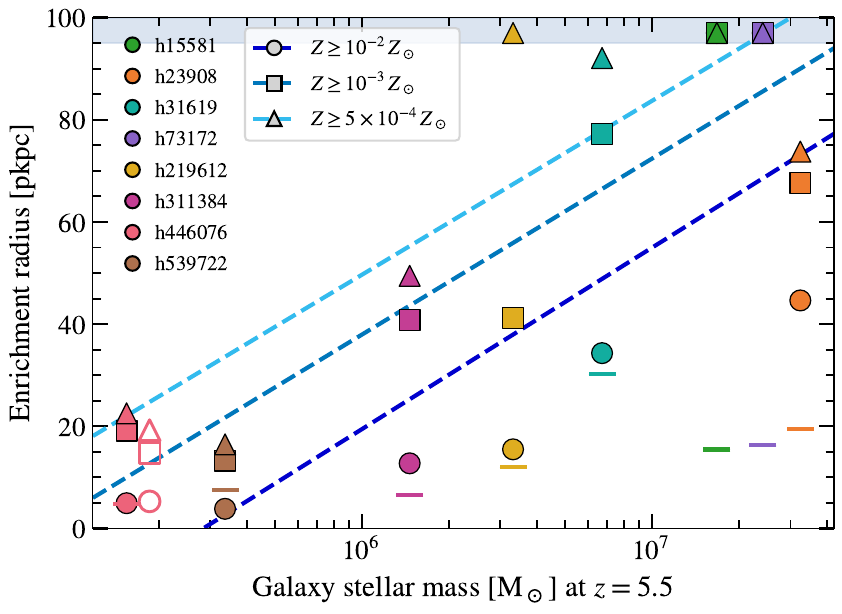}
  \includegraphics[width=0.49\textwidth]{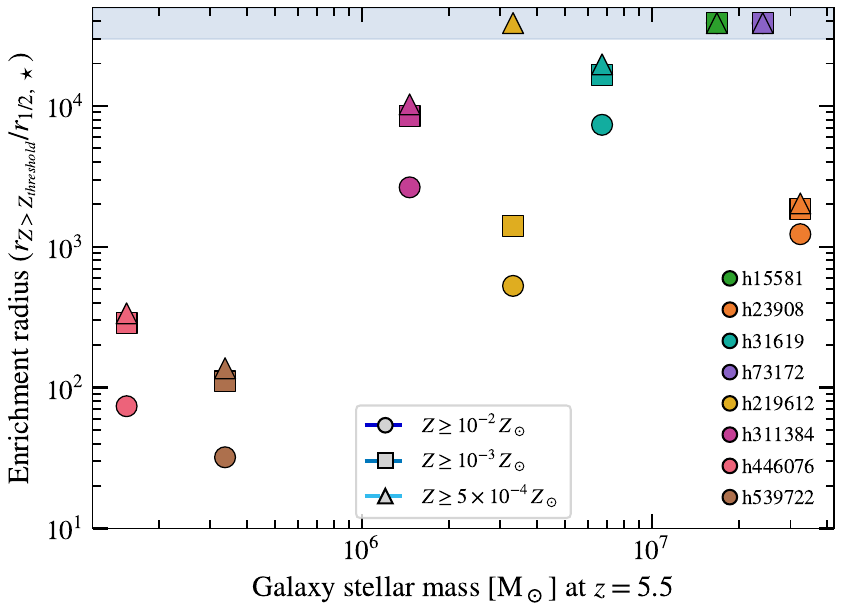}
  \caption{\textbf{\textbf{Extent of metal enriched regions in and around VESTRAL galaxies at $z=5.5$.}} \textit{Left:} Enrichment radii enclosing average radial metallicity above a given metallicity threshold, as a function of galaxy stellar mass at $z=5.5$. The circle, squares and diamonds correspond to enrichment radii of $0.01\,\Zsun$, $10^{-3}\,\Zsun$ and $10^{-4}\,\Zsun$ respectively. The dashed blue lines are fits across the considered thresholds from dark to light blue for highest to lowest thresholds. The corresponding open markers for h446076 are the enrichment radii from a test simulation of a much larger high-resolution volume (stellar mass offset for visibility; see text). On average, enrichment radii increase with galaxy stellar mass, however there is considerable scatter. The small horizontal lines of each color indicate the distance where the high-res region included in the analysis becomes aspherical, as before. \textit{Right:} The same enrichment radii, as a function of galaxy stellar mass, in this case normalized by the stellar half mass radii i.e. galaxy sizes. The corresponding ratios increase from $\sim 100$ at low mass to $\sim 10^4$ at high mass, indicating enrichment far beyond the sites of metal production. Some measurements are lower limits, and exceed the distances shown - these are placed by hand at the top of the panels, inside the gray bands.}
  \label{fig:enrich_rad_all}
\end{figure*}

A similar picture holds for all our VESTRAL galaxies. Figure~\ref{fig:enrich_rad_all} summarises it at $z=5.5$, showing the enrichment radii for the same three metallicity thresholds, as a function of galaxy stellar mass at $z=5.5$ (left panel). In terms of physical kpc, enrichment radii increase steadily for higher stellar mass galaxies. The dashed blue lines provide corresponding fits, for each of the three thresholds. However, there is a considerable scatter, and some galaxies are significant outliers. For example, some haloes at intermediate masses (e.g. h219612) have enrichment radii beyond $10\times\Rcrit$ for the lowest threshold of $5 \times 10^{-4}\,\Zsun$. Other haloes (e.g. h15581 and h73172) live in more crowded environments and/or have neighbouring galaxies that provide additional sources of enrichment. As a result, the metallicity profiles for these systems are flatter or can even have spikes upward at large distances, indicative of the enrichment regions of other galaxies. In these cases, we do not measure enrichment radii within our search distance of $10\times\Rcrit$, and place these markers at the top of the panel for display only.

The small horizontal lines for each galaxy show the same numerical check on our high-resolution regions as before. Namely, they show the distance when the Lagrangian regions become anistropic, due to the presence of the first low-resolution gas cell. These are smaller than the vast majority of the enrichment radii we measure. To understand if this causes a bias in our results, and to assess the reliability of these measurements, we run a test simulation. For h446076, at low resolution, we create new initial conditions with one hundred times larger volume in the high-resolution region. The corresponding distance to the nearest low-resolution gas cell increases from $\sim 2.2\,\Rcrit$ to $\sim 47\times\Rcrit$. The three open markers for this halo in Figure~\ref{fig:enrich_rad_all}, left panel, show the corresponding measurements of the enrichment radii, slightly offset to the right for visual clarity. We see that they are consistent with our fiducial measurements, where variation arises from the natural stochasticity of different runs of the same object. We therefore conclude that our enrichment radii are plausibly robust, even when they occur into the regime where our Lagrangian regions become aspherical.

Returning to our main results, we see that for all galaxy stellar masses, high enrichment levels of $Z \geq 0.01 \,\Zsun$ are confined to relatively smaller spatial extents ($\leq 20$\,kpc). Enrichment drops quickly beyond the radius corresponding to $Z \geq 10^{-3} \,\Zsun$. The contrast between the enrichment radii at different thresholds reflects the steep decline of metallicity with galactocentric distance: highly enriched gas is confined to smaller regions and lower-metallicity material reaches substantially larger distances. Such decline might also reflect a non-uniform distribution of the metals, likely due to non-isotropic or even collimated galactic-scale outflows \citep{smith27}, a natural result of winds emerging from galaxy disks \citep{Nelson-TNG50,Anirudh2027}.

Since metals are produced by stars, the stellar size of a galaxy provides a physically meaningful reference scale. Observationally, the extent of metal-bearing gas, as traced by [C\,{\sc ii}] emission, is also often compared with the stellar or UV size of galaxies, and found to exceed it at $z\sim4-7$ \citep{Fujimoto2019,Herrera2025}. To assess how far metals extend relative to the stellar body of their main galaxy according to VESTRAL, the right panel of Figure~\ref{fig:enrich_rad_all} shows the same enrichment radii, but normalized to the galaxy stellar half mass radii. The galaxy size-mass relation in VESTRAL is generally positive i.e. more massive galaxies are larger (see Table~\ref{Table:galaxies}), although there are significant complexities due to compaction events at intermediate mass \citep{nelson27a}. It is therefore not surprising that we see a similar trend between galaxy size normalized enrichment radii and mass.

\begin{figure*}
  \centering
  \includegraphics[width=0.49\textwidth]{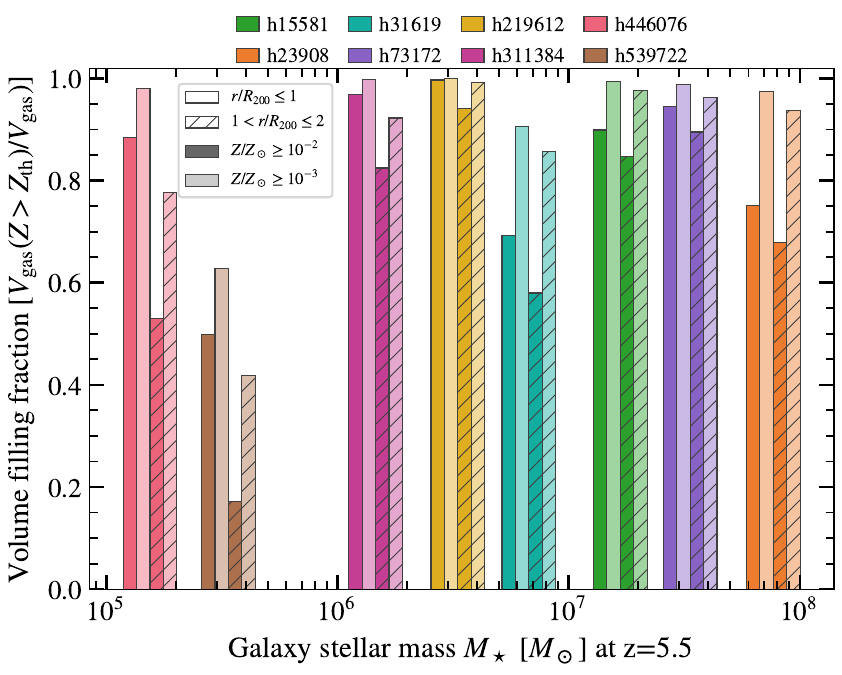}
   \includegraphics[width=0.49\textwidth]{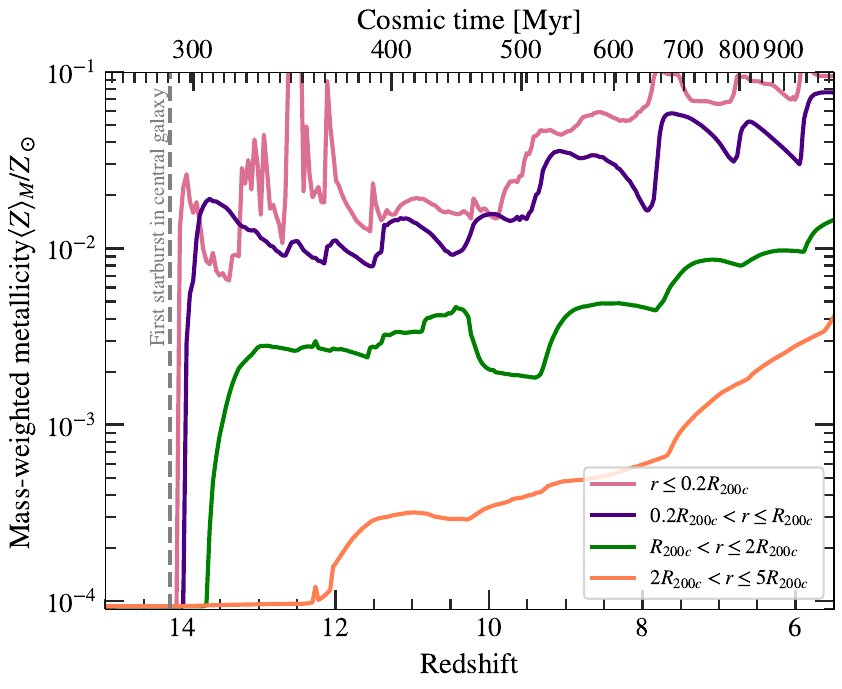}
   \caption{\textbf{Volume filling fraction of metal-enriched gas across VESTRAL haloes.} Left: volume filling fraction (VFF) of all target haloes at $z=5.5$ (different colors). For each halo, we compute the VFF for two different metallicity thresholds, and two different distance ranges, giving four bars. These are: $r/\Rcrit \leq 1$ and $Z/\Zsun > 0.01$ (dark solid), $r/\Rcrit \leq 1$ and $Z/\Zsun > 10^{-3}$ (light solid), $1 < r/\Rcrit \leq 2$ and $Z/\Zsun > 0.01$ (dark hatched), and $1 < r/\Rcrit \leq 2$ and $Z/\Zsun > 10^{-3}$ (light hatched). The mean VFFs for these four cases, across haloes, are 0.83, 0.93, 0.68, and 0.85, respectively. Note that each group of four bars has been shifted slightly left or right for visual clarity. Right: Evolution of mean metallicity in different spatial regions for a single halo (h311384). These are: $r \leq 0.2\,\Rcrit$ (pink), $0.2\,\Rcrit < r \leq \Rcrit$ (purple), $\Rcrit < r \leq 2\,\Rcrit$ (green), and $2\,\Rcrit < r \leq 5\,\Rcrit$ (orange).}
   \label{fig:vff_meanZ}
\end{figure*}

The values of this ratio are, however, large. They range from $\sim 100$ for low-mass galaxies to $\sim 10^4$ in some cases. In fact, five of our eight galaxies host a nuclear star cluster at $z=5.5$ \textcolor{blue}(Pillepich et al. in prep), which can bias their stellar half-mass radii to very small values, of only a few pc in four of them (Table~\ref{Table:galaxies}): for these galaxies, the normalised enrichment radii are correspondingly large. Amid this complexity and the fact that measures of galaxy size can fluctuate strongly in time \citep{nelson27a,Anirudh2027}, Figure~\ref{fig:enrich_rad_all}, right panel, shows that metal enrichment extends far beyond the regions where metals are actually produced, i.e. by stars. This suggests that early supernova explosions in compact, low-mass galaxies can efficiently transport mass (and so metals) at sufficient velocities to reach large distances \citep{smith27,saha27} to distances several orders of magnitude beyond their production sites.

\subsection{Volume filling fractions of metal-enriched gas}

Although metals can reach large distances, they do not necessarily fill all the space out to such distances. For instance, in the context of observations, metal absorption in quasar sightlines can arise from small regions \citep{crighton15}, with detectable cosmic incidence rates even when enriched gas occupies only a small fraction of the total IGM volume \citep[e.g.][]{Oppenheimer2009, Booth2012}. Similarly, the enrichment radii we estimate could be in fact driven by small overdensities of metal-rich gas. We therefore measure the volume filling fraction (VFF) of metal-enriched gas within a radius of $2\times\Rcrit$. The VFF is defined as the ratio of the total volume occupied by gas cells exceeding a given metallicity threshold to the total volume of all gas cells within the region of interest.

Figure~\ref{fig:vff_meanZ} shows the VFF of metal-enriched gas in VESTRAL haloes at $z=5.5$ as a function of galaxy stellar mass, both inside the halo (\(r<\Rcrit\), solid bars) and in the surrounding shell (\(\Rcrit\leq r\leq 2\times\Rcrit\), hatched bars). The VFF decreases with distance and with metallicity threshold. Within the shell between one and two times $\Rcrit$, the mean VFF across our galaxy sample is $0.83$ for $Z / \Zsun > 10^{-2}$ but only $0.68$ for $Z / \Zsun > 10^{-3}$, whereas in the halo itself, the mean VFF is $0.93$ for $Z / \Zsun > 10^{-2}$ and $0.85$ for $Z / \Zsun > 10^{-3}$. At \(z=5.5\), gas with \(Z\geq10^{-3}\,Z_\odot\) fills at least 90 per cent of the volume inside \(\Rcrit\) in seven of the eight haloes. The VFF decreases and becomes more variable at larger distances, with the largest halo-to-halo scatter at \(Z\geq10^{-2}\,Z_\odot\) for the shell, where it ranges from 0.17 to 0.94. The efficiency by which supernovae generate galactic winds may influence the VFF of metals in the intergalactic medium \citep{Furlanetto2003}. For instance, for \(Z\geq10^{-2}\,Z_\odot\), the two haloes with the least SN energy injected over the preceding 100 Myr (not shown) have the lowest VFF fractions (0.17 for h539722 and 0.53 for h446076) in this shell. 

In the right panel of Figure~\ref{fig:vff_meanZ} we show the evolution of the mass-weighted mean metallicity at different distances from a prototypical galaxy (i.e. h311384) .  The mean metallicity increases almost quasi-instantaneously to the outer regions of the halo, and then to twice and five times the virial radius after a delay of several tens of Myr. The mass-weighted mean metallicity in the \(\Rcrit<r\leq2\times\Rcrit\) shell first surpasses \(10^{-2}\,Z_\odot\) near \(z=6\) and reaches \(\simeq0.014\,Z_\odot\) by \(z=5.5\). At that epoch, the VFFs of h311384  (magenta bars in the left panel) show that gas above \(10^{-2}\,Z_\odot\) fills about 82 per cent of the corresponding volume, rising to 92 per cent for a lower threshold of \(10^{-3}\,Z_\odot\). Inside \(\Rcrit\), the two inner radial bins have mean metallicities of \(\sim 0.1\,Z_\odot\), and about 97 per cent of their combined gas volume exceeds \(10^{-2}Z_\odot\). Enrichment thus reaches the outer reigons later and at roughly one-sixth the mean metallicity of the inner volume. Moreover, the most rapid fluctuations in metallicity occur within \(0.2\Rcrit\), soon after the first starburst. Short-lived peaks become less pronounced with radius, giving way to broader rises and dips at \(1\!-\!2\,\Rcrit\) and a nearly monotonic increase at \(2\!-\!5\,\Rcrit\). The smoother evolution at \(1\!-\!2\,\Rcrit\), where gas above \(10^{-2}\,Z_\odot\) fills about 82 per cent of the volume by \(z=5.5\), traces metals from successive enrichment episodes (described later).

\begin{figure*}
  \centering
  \includegraphics[width=0.85\textwidth]{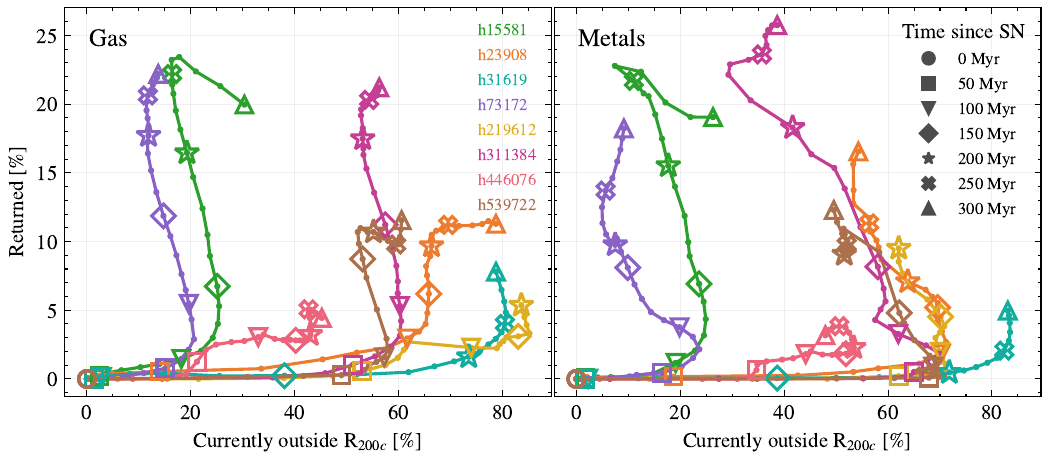}%
  \caption{\textbf{Escape versus recycling fate of gas initially close to supernova explosions in VESTRAL galaxies.} We first select all gas within $1\,\mathrm{ckpc}$ of each supernova explosion that occurs during the first $50\,\mathrm{Myr}$ immediately after the first star of each halo forms. We then follow these tracers forward in time for 300\,Myr. The resulting trajectories show the fraction of gas mass (left panel) or metal mass (right panel) that is currently outside the halo (x-axes), or has been outside but has returned (y-axes). In both cases, the halo boundary is the instantaneous $\Rcrit$. After 50\,Myr (square markers), approximately 15–40 per cent of the tracked gas mass lies outside the halo, while a small but nonzero fraction has already recycled back. The increase in returned metal mass fraction is broadly associated to a decreasing metal mass outside $\Rcrit$, indicating partial i.e. incomplete halo scale metal recycling.}
  \label{fig:gas-metal-perc}
\end{figure*}

This analysis shows that larger enrichment radii do not necessarily mean that metals fill a larger fraction of the volume around the halo. At $Z\geq10^{-2}\,\Zsun$, for example, h31619 has more than twice the enrichment radius of h219612 (35 versus 16 pkpc), yet a smaller fraction of the volume between 1 and $2\times\Rcrit$ exceeds that threshold (58 versus 94 per cent). Taken together, the enrichment radius and the volume filling fraction describe complementary aspects of metal dispersal: how far metals reach, and how much of the surrounding gas is enriched above a given threshold.

\subsection{Tracing large-scale metal flows around the first supernovae} \label{Sec:tracer}

The metal enrichment around VESTRAL galaxies is carried in galactic-scale outflows that are driven by supernova feedback \citep{smith27}. Supernova explosions not only enrich their immediate surroundings, but also entrain already enriched gas and metals from previous SN explosions \citep{saha27}. To directly follow the metal flows from the centres of galaxies into the IGM, we turn to Lagrangian tracers to track gas near SN explosions.

 We select all gas within a $1\,\mathrm{ckpc}$ spherical region around each supernova explosion that occurs during the first $50\,\mathrm{Myr}$ immediately after the first star of each halo forms. We then follow the associated tracers 300\,Myr forward in time, after each explosion. This selection captures gas potentially influenced by each supernova, including both newly enriched gas and gas containing pre-existing metals. However, supernovae in VESTRAL are highly clustered in both space and time \citep{saha27}, so this enrichment is often collective in nature. In addition, given the small $\mathcal{O}(\mathrm{10\,pc})$ stellar sizes of the galaxies at these epochs \citep[see][]{nelson27a}, our region samples a substantial fraction of the host galaxy, and lets us trace the metals the galaxy produces and transports around that time.

\subsubsection{Fate of Enriched Gas}

\begin{figure}
\centering
  \includegraphics[width=0.46\textwidth]{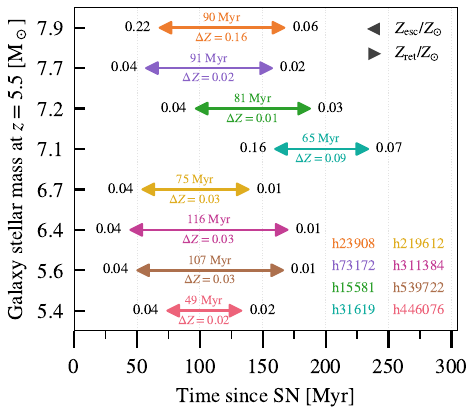}%
  \caption{\textbf{Time-scale and metallicity evolution of halo-recycled gas in VESTRAL.} For gas selected initially close to supernovae, we consider only tracers that have left the halo and then later returned within it, based on the evolving $\Rcrit$, up to 300\,Myr later. Each horizontal line with arrows shows one halo. The left triangle marks the mean outward crossing time, and the right triangle gives the mean return time. Both are measured since the time of the SN explosion. The values beside the triangles give the mean gas metallicity at the time of crossing (left) and return (right). The text above and below each line gives the mean recycling time and change in metallicity, respectively. Characteristic halo-scale recycling timescales are $\sim 50-100$\,Myr, over which time the returning gas decreases slightly in its metallicity.}
  \label{fig:recyc}
\end{figure}

Previous studies have found that although supernovae enrich their host galaxies, their outflows may be too short-lived to sustain widespread IGM enrichment \citep{Muratov2013b}. Thus, the long-term contribution of galactic outflows to IGM enrichment depends on the balance between metal ejection, reaccretion, and subsequent re-ejection \citep{Bertone2007,Christensen2018}.  

Figure~\ref{fig:gas-metal-perc} quantifies how much metal-enriched gas, initially selected and tracked near the first supernovae, reaches and remains beyond the halo boundary. Each trajectory shows the percentage of tracked gas mass (left) or metal mass (right) currently outside the instantaneous $\Rcrit$ (x-axis), and the percentage that has returned and is again currently inside (y-axis). Their sum gives the percentage that has crossed outward through $\Rcrit$ at least once by that time \footnote{Since $\Rcrit$ grows with time, at each epoch, the exterior metal fraction measures how much of the tracked metal mass lies beyond this evolving halo boundary, irrespective of its kinematics e.g. direction of motion. This sum increases only when tracked gas crosses outward through $\Rcrit$ for the first time, else it stays constant.}. The remaining percentage corresponds to material that has never left the halo and is omitted from the analysis. Open markers indicate the time elapsed since the corresponding explosion, in 50\,Myr steps, as shown in the legend.

Several behaviors are visible in these trajectories. (1) The outside fraction can rise while the returned fraction stays constant: the rise equals the fraction of tracked mass crossing $\Rcrit$ outward for the first time. (2) The outside fraction falls while the returned fraction rises: a period of strong recycling, when more tracked mass crosses inward than outward through $\Rcrit$. (3) The outside fraction stays constant while the returned fraction rises: inward and outward crossings balance in mass, and the fraction that has never left falls by the same amount that the returned fraction rises. (4) The returned fraction falls while the outside fraction rises: more previously returned gas crosses outward through $\Rcrit$ again than gas crosses back inside during the interval. Any rise in the outside fraction beyond the decline in the returned fraction comes from gas crossing outward for the first time. (5) Both the returned and outside fractions fall: for total gas mass this is impossible, as it would require the fraction that has never left $\Rcrit$ to increase. However, this can occur for metals, i.e. due to local metal production inside the halo.

Across all haloes, we see broadly similar behaviors. Gas that exits the halo within the first 50\,Myr since the SNe does not return. In contrast, gas that leaves the halo after this time-scale tends to return. This is expected, as in VESTRAL the first material to reach the halo boundary is traveling the fastest, making it more likely to escape \citep[it is also likely to be higher in metallicity;][]{smith27}. During the first $\sim 50-100$\,Myr (between square and inverted triangles) after each SN explosion, the outside fraction rises, while the returned fraction remains negligible. The early evolution therefore primarily reflects first-time crossings of the evolving halo boundary. In several haloes, a larger fraction of the tracked metals than of the tracked gas lies outside $\Rcrit$, indicating that the exterior gas is more metal-rich, on average, than the tracked gas as a whole. After $\sim 50-100$\,Myr, gas return becomes non-negligible in nearly all haloes.

In most systems, the outside fraction continues to rise briefly as gas starts to return, until $\sim 200$\,Myr. It then declines, while the returned fraction rises over $\sim 80$–$200$\,Myr, indicating net inward crossing across the evolving $\Rcrit$. The subsequent rise in the outside fraction marks a shift back to net outward transport (see Section~\ref{sec:dynamical}). By 300\,Myr, the fraction of tracked metal mass that has returned back inside $\Rcrit$ ranges from a few per cent to $\sim 25$ per cent across the sample. In many haloes, the outside metal fraction declines more than the outside gas fraction between 100\,Myr and 300\,Myr, indicating that the tracked gas remaining beyond $\Rcrit$ becomes less metal-rich on average, possibly due to mixing and dilution.

\begin{figure*}
  \centering
  \includegraphics[width=\textwidth]{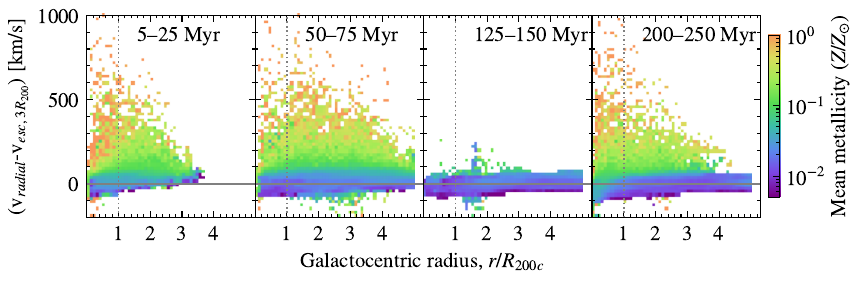}%
  \caption{\textbf {Preferential escape of metal-rich gas in supernova-driven outflows (h311384).} For supernovae occurring during the first \(50\,\mathrm{Myr}\) since the first stars form in the galaxy, gas initially within \(1\,\mathrm{ckpc}\) of each explosion site is tracked. In each panel, \(v_{\mathrm{radial}}-v_{\mathrm{esc,3\Rcrit}}\) is plotted against galactocentric radius for a different time interval after the corresponding explosion. Here, \(v_{\mathrm{esc, 3\Rcrit}}\) is defined as the minimum speed required to reach \(3 \Rcrit\) from the gas parcel’s current radius. At distinct epochs, fast, metal-rich gas is found beyond \(2~\Rcrit\), suggesting that enriched material is transported out of the halo into the nearby IGM during episodes of supernova-associated outflow.}
  \label{fig:energy_rad_metal}
\end{figure*}

Figure~\ref{fig:recyc} quantifies the change in metallicity, and the recycled return times, of tracked gas. We consider \textit{only} tracers that first cross beyond the halo (time evolving $\Rcrit$) and later also return within it. The left and right arrows mark the mean times of exit and re-entry, respectively, measured from each associated SN explosion. For the gas population as a whole, outward crossings of $\Rcrit$ typically occur shortly after the associated SN explosion, on time-scales of $\sim 50-100$\,Myr. The value beside each arrow gives the mean metallicity of the returning gas at that crossing, in units of $\Zsun$. The time above the arrow is the mean excursion time $t_{\rm exc}$ that gas spends outside $\Rcrit$ before returning. The value below the arrow gives the difference between the mean metallicities at exit and re-entry. 
 
Recycled gas returns within $R_{200}$ after spending $\sim 50$--$120\,{\rm Myr}$ outside the halo. This is $\sim 5$--$25$ per cent of the Hubble time at the epoch of escape. Because only return within $\sim 300\,{\rm Myr}$ of the SN are counted, these values describe the fast-recycling part of the escaping gas. During the excursion outside the halo, the metallicity of the gas also decreases. We define the effective dilution time as $t_{\rm dil}=\langle t_{\rm exc}\rangle/\langle \ln(Z_{\rm esc}/Z_{\rm ret})\rangle$, and Table~\ref{tab:return_times} shows the resulting values of $t_{\rm exc}$ and $t_{\rm dil}$ for our galaxy sample. This dilution time is $\approx 64$--$80\,{\rm Myr}$ in six of the eight haloes, comparable to the excursion time. 

The maximum galactocentric radius reached by the returning gas parcels averages
$1.2$-$1.7\,\Rcrit$, across all VESTRAL haloes (Table~\ref{tab:return_times}). The 16th--84th percentile
range of these radii lies within $\sim 2\,\Rcrit$, although a small number of parcels rcan each
$3$--$5\,\Rcrit$ before returning. Despite these modest distances, gas typically returns with a metallicity lower by a factor of $2$--$4$ than at its outward crossing. Since the dilution and excursion times are also comparable, this suggests that mixing with less enriched gas in the immediate surroundings of the halo can substantially dilute the enriched outflows. Thus, even gas that recycles can deposit metals beyond the host halo, for at least tens of Myr if not longer.

{\renewcommand{\arraystretch}{1.4}
\begin{table}
    \centering
    \caption{Mean time between first leaving and first returning to $R_{200}$ for recycled gas, averaged over all tracers initially located close to supernovae. This excursion time $t_{\rm exc}=t_{\rm ret}-t_{\rm esc}$ is given in Myr and in units of the Hubble time $t_{\rm H}$, evaluated at the epoch of escape. The next column is the mean effective metallicity dilution time $t_{\rm dil}$, computed from the mean metallicities at escape and return. Only tracers that actually return within the halo by $\sim 300$\,Myr are included in this analysis. The last column is the mean galactocentric radius reached by recycled gas, before it returns. The subscripts and superscripts indicate the corresponding 16th and 84th percentiles.}
    \label{tab:return_times}
   \begin{tabular}{lcccc}
    \hline
    Halo & $t_{\rm exc}$ [Myr] & $t_{\rm exc}/t_{\rm H}(z_{\rm esc})$ & $t_{\rm dil}$ [Myr] & $\rm r_{return}^{max} \,[\Rcrit]$\\
    \hline
    h15581  & $81\,_{21}^{139}$  & $0.13\,_{0.03}^{0.22}$ & $134\,_{-183}^{377}$ & $1.4\,_{1.1}^{1.7}$\\
    h23908  & $90\,_{13}^{171}$  & $0.18\,_{0.02}^{0.34}$ & $634\,_{10}^{120}$   & $1.6\,_{1.1}^{2.1}$\\
    h31619  & $65\,_{18}^{118}$  & $0.08\,_{0.02}^{0.14}$ & $68\,_{-13}^{235}$   & $1.2\,_{1.0}^{1.4}$\\
    h73172  & $91\,_{18}^{161}$  & $0.14\,_{0.03}^{0.26}$ & $74\,_{12}^{201}$    & $1.4\,_{1.0}^{1.7}$\\
    h219612 & $75\,_{18}^{138}$  & $0.12\,_{0.03}^{0.22}$ & $77\,_{11}^{237}$    & $1.3\,_{1.1}^{1.6}$\\
    h311384 & $116\,_{32}^{201}$ & $0.23\,_{0.06}^{0.40}$ & $94\,_{10}^{266}$    & $1.7\,_{1.1}^{2.4}$\\
    h446076 & $50\,_{6}^{105}$   & $0.05\,_{0.01}^{0.10}$ & $102\,_{-87}^{349}$  & $1.2\,_{1.0}^{1.3}$\\
    h539722 & $86\,_{39}^{167}$  & $0.14\,_{0.06}^{0.29}$ & $80\,_{18}^{233}$    & $1.6\,_{1.1}^{2.1}$\\
    \hline
\end{tabular}
\end{table}
}

One caveat of this analysis is that because $\Rcrit$ evolves, re-entry reflect both inward gas motion and growth of the halo boundary. This could even overrun previously ejected material, regardless of its motion. This complicates the physical interpretation of the time interval over which gas remains outside the halo. To better assess the ability of metals to escape long-term, we therefore turn to kinematics.

\begin{figure*}
  \centering
  \includegraphics[width=\textwidth]{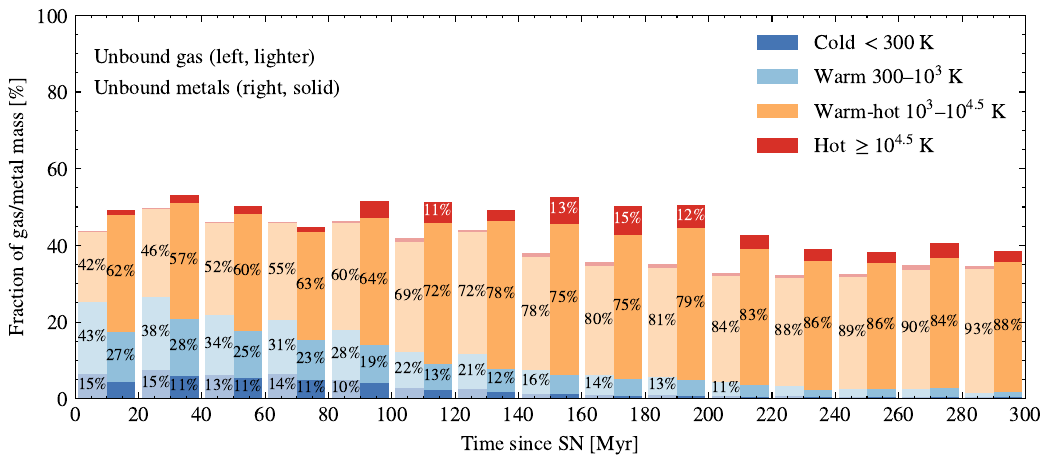}%
  \caption{\textbf{Evolution of the phase composition of halo escaping i.e. unbound gas in VESTRAL.} The mass fractions of unbound gas (lighter) and metals (darker) with respect to the total tracked gas and metal mass, selected in the vicinity of supernovae as before, and plotted as a function of time since the SN. The bar heights correspond to the share in the total gas/metal budget while the percentages are the fraction of the total unbound gas. In most time bins, the unbound fraction is higher for metals than for gas, and the hot phase accounts for a larger share of the unbound metal mass than of the unbound gas mass.}
  \label{fig:temp_area_tr}
\end{figure*}

\subsubsection{Dynamical escape of metals into the IGM}
\label{sec:dynamical}

Figure~\ref{fig:energy_rad_metal} shows the radial velocity of gas as a function of galactocentric distance, for the same tracked gas initially located around the sites of supernova explosions. In particular, we compute the radial velocity excess \(v_{\rm radial}-v_{\rm esc}\), where \(v_{\rm esc}\) is the minimum outward radial velocity required for gas at its current radius to reach \(3\,\Rcrit\), assuming the influence of gravity alone. Each panel covers a different interval since the corresponding SN explosion, and the color gives the mean metallicity in each bin. Positive values indicate that the gas can reach \(3\Rcrit\) i.e. under the assumption of ballistic motion, while gas with negative values cannot. 

At fixed distance, gas with a larger positive velocity excess has higher metallicity. This trend is visible even inside \(\Rcrit\). At $5-25$\,Myr post explosion (first panel), the largest velocity excesses occur mainly at small galactocentric radii. By $50-75$\,Myr (second panel), fast, enriched gas extends well beyond \(\Rcrit\), showing the outward transport of metals. At $125-125$\,Myr (third panel), the large positive excesses seen in the earlier panels largely disappears as star formation quiets down and no recent outflows are present. Finally, at $200-250$\,Myr (last panel), enriched gas is again clear inside the galaxy, moving rapidly outward, driven by a later episode of renewed acceleration by subsequent supernovae.

\subsubsection{Phase structure of metals in unbound gas}

We classify the tracked gas as unbound if its outward radial velocity exceeds the ballistic speed required to reach \(3R_{200c}\), or if it already lies at or beyond this radius, irrespective of its velocity. Figure~\ref{fig:temp_area_tr} shows the fractions of the total selected gas mass (lighter) and metal mass (darker), as a function of time, as well as phase (four different colors). In particular, we separate gas into cold ($<300$\,K; dark blue), warm ($300-1000$\,K; light blue), warm-hot ($1000-10^{4.5}$\,K; orange), and hot ($\ge 10^{4.5}$\,K; red) temperature ranges, stacking across all haloes in our sample. The height of each bar gives the unbound fraction of the total gas/metal mass in that phase, and at that time, since explosion. Percentage labels within the colored segments give the phase composition of the unbound component.

The fraction of selected gas mass classified as unbound rises from approximately 44 per cent at $0-20$\,Myr to 50 per cent at $20-40$\,Myr, then declines to 34 per cent by $300$\,Myr. Cold and warm gas together account for $\sim 50$ per cent of the unbound gas mass during the first 40\,Myr. Their contribution subsequently declines, until the warm-hot phase (\(10^3 \leq T < 10^{4.5}\,\mathrm{K}\)) accounts for $\gtrsim 90$ per cent of the unbound gas mass by the final time. At most times, the fraction of metals residing in unbound gas exceeds the corresponding fraction of total  tracked gas, indicating that the unbound component has a higher mean metallicity than all gas as a whole.

The warm-hot phase always contains the majority of the unbound metal mass. For example, at $160-180$\,Myr, the hot phase contains $\sim 15$ per cent of the unbound metals but only $\sim 3$ per cent of the unbound gas, corresponding to $\sim 8$ per cent of all tracked metals but only about 1 per cent of all tracked gas. Thus, the escaping hot phase has a higher mass-weighted mean metallicity than the unbound gas as a whole, whose mean metallicity is already higher than the general gas reservoir.

\subsection{Elemental abundance patterns}

\begin{figure}
  \centering
  \vspace{-1em}
  \includegraphics[width=1.\columnwidth]{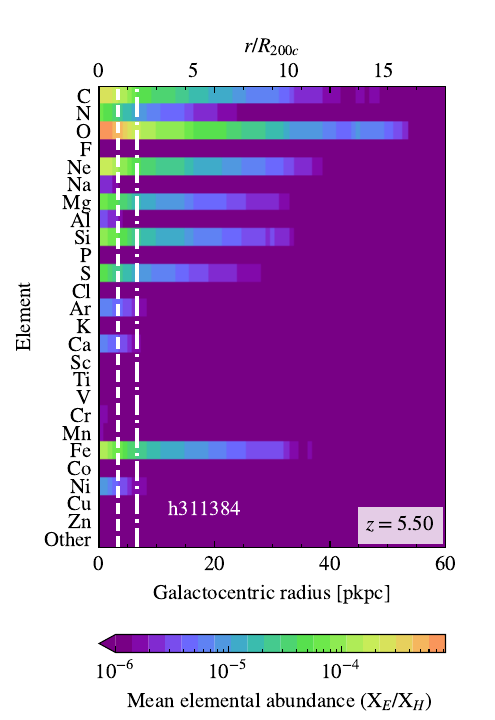}
  \caption{\textbf{Radial distribution of specific metals in VESTRAL (h311384).} Colors show the mean abundance of each element relative to hydrogen  ($\mathrm X_E/{X_H} $) as a function of galactocentric radius, in terms of kpc (lower axis) and in units of \(R_{200c}\) (upper axis), in $0.25 \Rcrit$ wide bins around the galaxy. The $\alpha$-elements O, Ne, Mg, and Si, together with C and Fe, are the most abundant metals immediately beyond \(R_{200c}\), whereas N, S, and Ni are also present at lower abundances, indicating the role of core collapse SNe in dispersing metals in the IGM.}
  \label{fig:element_frac_single}
\end{figure}
  
\begin{figure*}
  \centering
  \includegraphics[width=0.8\textwidth]{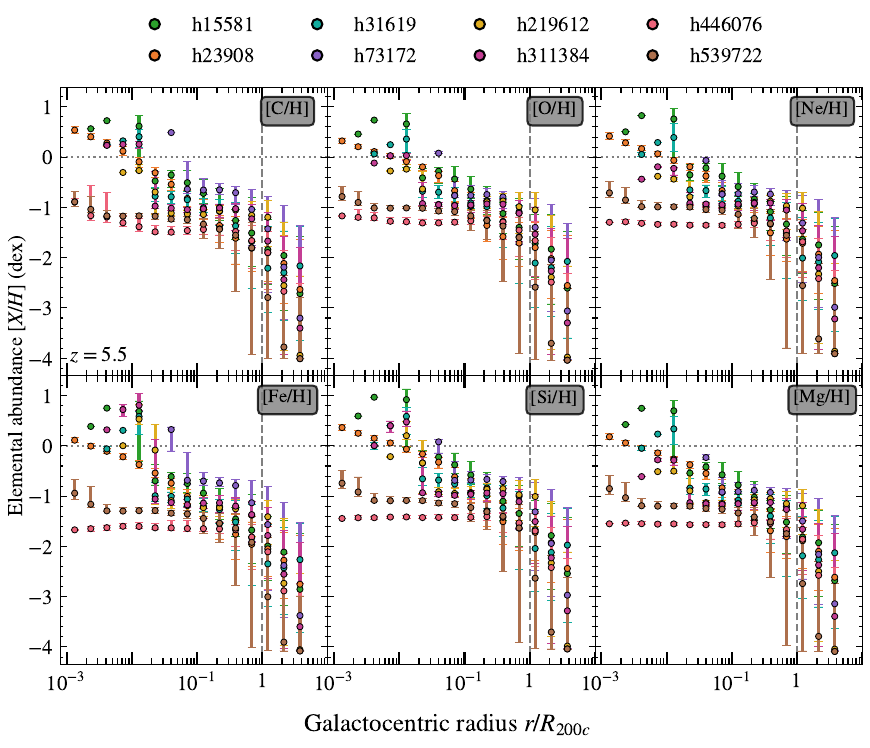}
  \caption{\textbf{Radial abundance profiles of dominant metal species in VESTRAL.} The figure shows the median elemental fraction of O, C, Ne, Fe, Si and Mg in VESTRAL haloes at $z=5.5$ (points), while errorbars denote the 16th to 84th percentiles. Abundance profiles show broadly similar, monotonically declining behavior beyond galactocentric radii of $\gtrsim 0.1 \Rcrit$, although with galaxy-to-galaxy variation in the slopes and large-distance normalizations.}
  \label{fig:element_frac_all}
\end{figure*}

Figure~\ref{fig:element_frac_single} shows the radial elemental abundance profiles of the representative halo h311384 at $z=5.5$ for all the metal species explicitly tracked in VESTRAL. The profiles show the gas mass-weighted mean elemental-to-hydrogen mass ratios, $X_{E}/X_{\rm H}$, out to $\sim 15\times\Rcrit$, where $X_{E}$ is the mass fraction of the respective element and $X_{H}$ the mass-fraction of hydrogen. As previously seen in Figure~\ref{fig:metal_pr}, the metal enrichment is strongly centrally concentrated with C, O, Ne, Mg, Si and Fe reaching $\sim 10^{-3}$--$10^{-2}$ in the innermost regions and declining to $\sim 10^{-4}$ by $\Rcrit$. The metals at radii beyond $\Rcrit$ are dominated by the $\alpha$-elements (O, Ne, Mg and Si, with S at a much lower level), while Fe is also present.

This pattern is expected for enrichment dominated by core-collapse supernova (CCSN) yields \citep[e.g.][]{Kobayashi2020}. At this epoch ($\sim 1$~Gyr after the Big Bang) the delayed Type~Ia contribution is small. The prevalence of $\alpha$-elements outside $R_{\rm 200c}$ therefore suggests that CCSN prefferentially carry enriched gas produced by their own massive progenitors to circumgalactic and intergalactic scales. C is also one of the dominant metals outside $R_{\rm 200c}$. It can also be produced by AGB stars, and future work can quantify the contributions from different enrichment channels, as these are also explicitly tracked in VESTRAL. The C abundance lies below that of O at most radii, which is consistent with massive-star enrichment. The C/O profile, as well as other metal abundance ratios, will provide valuable, observationally accessible signatures of different enrichment mechanisms \citep{Nomoto2013}.

Figure~\ref{fig:element_frac_all} shows the median profiles of O, C, Fe and Si abundances, for all the VESTRAL galaxies in our sample. The elemental abundances are expressed relative to the solar photospheric abundances of \citet{Asplund2021}.\footnote{For each element E, the solar-normalized abundance is defined as $[\mathrm{E/H}] = \log_{10}[(X_E/X_H)/(X_E/X_H)_\odot]$, where $X_E$ and $X_H$ are the elemental and hydrogen mass fractions, respectively.} In each radial bin, we report the median value, with error bars giving the 16th–84th percentile range.

These profiles reveal substantial diversity in both the concentration of enrichment and the relative elemental composition of halo gas. Radial bins in the inner regions of the halo ($\lesssim 0.01 \Rcrit$), exhibit solar or supersolar abundances for most elements, except in haloes h539722 and h446076, which are consistently sub-solar.  The relative elemental abundances of elements in different haloes are diverse in these inner regions. Radially outwards, the profiles show broadly similar sub-solar median elemental fractions (with a small scatter), which decreases strongly outside the halo virial boundary.  Most profiles steepen beyond $\Rcrit$, although the decline varies substantially between systems. For example, h31619 maintains a median \([\mathrm O/\mathrm H]\simeq-2.1\) from just outside $\Rcrit$ to the outermost bin at \(r\simeq4 \Rcrit \). At the same outer radius, h539722 reaches \([\mathrm O/\mathrm H]\simeq-4\), nearly two orders of magnitude lower. The percentile ranges also widen in outer bins, indicating that gas at comparable distances from the same galaxy can have markedly different abundances. For individual haloes, the relative elemental abundance patterns beyond $\Rcrit$ broadly resemble those in the outer halo ($0.5 \leq r/R_{200c} \leq 1$). This suggests that the CGM and near-field IGM have a shared enrichment origin, resulting from the transport of metals out of the galaxy by feedback-driven galactic- and halo-scale outflows.

\section{Summary and Conclusion}
\label{Sec:Conclusions}

In this work we investigate the large-scale metal enrichment around low-mass galaxies during the epoch of reionization using the newly developed VESTRAL suite of high-resolution, galaxy formation simulations \citep{nelson27a}. By combining a star-by-star treatment of the ISM with individually resolved supernova explosions, these simulations explicitly resolve the production of metals by stars, their distribution into the local ISM, and their ejection out of galaxies and haloes in phase-resolved, feedback-driven outflows \citep{smith27}. 

We quantify the spatial extent, volume filling fractions, and chemical composition of enriched gas around galaxies with a particular focus on gas beyond the virial radii of their host haloes. By tracking metal flows through time, we identify the thermal phases that transport metals beyond the halo, and follow their subsequent evolution as they escape their host haloes in the nearby IGM. Our main results are as follows:

\begin{enumerate}
    \item Galaxies with stellar masses $10^{5.5-8}\,\Msun$ at $z=5.5$ can enrich their surroundings with metals, to levels of $\sim 10^{-3} - 10^{-2}\,\Zsun$ out to radii of $\sim 5\times\Rcrit$ within just a few tens of Myr following their first star formation events (Figure \ref{Fig:visual_ex}). By $z=5.5$, this enrichment varies from galaxy to galaxy, in terms of its level, extent, and large-scale morphology (Figure \ref{Fig:visual_all}).
   
    \item These metals are transported from the small-scale sites of metal production out of the galaxy, and well beyond its halo, by feedback-driven galactic- and halo-scale outflows. Between $1 < r/\Rcrit < 5$, most metals reside in the warm-hot ($10^3-10^{4.5}$\,K) and hot ($> 10^{4.5}$\,K) phases (Figure~\ref{Fig:phase_space_ex}). 

    \item We define the enrichment radius as the maximum distance at which the radial profile of gas-phase metallicity exceeds a given threshold. Enrichment radii grow with time and quickly extend beyond the halo itself (Figure~\ref{fig:metal_pr}). For instance, around h311384, a low-mass galaxy with $\simeq10^6\,\Msun$ in stars and a halo with $\Rcrit \sim 3$\,kpc at $z=5.5$, the metals produced in the initial burst of star formation at $z\sim14$ are ejected outwards, and gas with an average metallicity of $0.01\,\Zsun$ extends beyond $\Rcrit$ about 200\,Myr later.
    \item Across our galaxy sample, enrichment radii correlate with galaxy stellar mass, albeit with significant scatter. At all masses, high enrichment levels of $Z \geq 0.01 \,\Zsun$ are confined to relatively smaller spatial extents ($\leq 20$\,kpc). However, more modest enrichment levels of $Z \geq 10^{-3} \,\Zsun$ reach out to $\sim 80$\,kpc at $z=5.5$. Relative to the galaxy stellar sizes, i.e. the regions where metals are produced, enrichment radii are factors of $\sim 100$ to $\sim 10^4$ larger (Figure \ref{fig:enrich_rad_all}).

    \item Enriched gas fills most of the volume within the halo, but a smaller and more variable fraction of the volume beyond it: between one and two virial radii, typically $70-85$ per cent of the volume is enriched above $10^{-2}-10^{-3}\,\Zsun$, depending on the threshold, but as little as 17 per cent in some haloes. Metal-rich gas is thus patchy, and larger enrichment radii do not necessarily imply that metals fill a larger fraction of the volume outside the halo (Figure~\ref{fig:vff_meanZ}).
    \item We use a Lagrangian tracer analysis to follow the flow of gas and metals initially located close to the sites of supernovae (SNe). Gas that leaves the halo within the 50\,Myr of the SNe does not return, while gas that takes longer to escape tends to return. Gas outside of haloes can actually be preferentially more metal-rich, on average, than gas that remains (Figure \ref{fig:gas-metal-perc}). Considering gas that recycles back into the halo, we find a fast-recycling time-scale of $50-120$\,Myr, depending on halo. This recycled gas reaches a mean distance of $\sim 1.7\times\Rcrit$ before returning, experiencing dilution during this excursion, and returning with metallicities lower by a factor of $2-4$ than when initially ejected out of the halo (Figure \ref{fig:recyc}). However, only 5-20 per cent of the escaping metal-bearing gas returns to its host halo within \(\sim300\) Myr of the supernova, suggesting that enrichment beyond the halo persists for hundreds of Myr.
    
    \item Connecting to kinematics, we find that gas with a larger outflow velocity has higher metallicity (at fixed distance), within the halo as well as without. This suggests that metal enrichment of the surrounding IGM is not necessarily dominated by the mass-dominant phase, but rather by a relatively small fraction of hot, high-velocity, metal-rich gas that is most capable of escaping the halo (Figure \ref{fig:energy_rad_metal}). In fact, unbound gas has a higher mean metallicity, and the majority of this unbound metal mass is in the warm-hot phase (Figure \ref{fig:temp_area_tr}). 
    \item Elemental enrichment patterns indicate that O, C, Fe, and Si are the dominant elements outside of the halo, between $\Rcrit-5\times \Rcrit$, at $z=5.5$. These all reach solar-normalized abundances of $-3$ to $-2$, relative to hydrogen (Figure \ref{fig:element_frac_single}). The relative abundances in both the halo and the near-field IGM suggest that these two regimes have a common enrichment origin (Figure \ref{fig:element_frac_all}).
\end{enumerate}

The VESTRAL simulations show an efficient transport of metals out of galaxies by feedback-driven winds. This implies that the intergalactic medium in the early Universe may not be pristine, if a low-mass galaxy is sufficiently nearby. This enrichment is, however, patchy: metals reach large distances, but do not fill all of the volume around galaxies. Enrichment radii can reach several, and up to ten, times the size of the halo, implying that this enriched gas could also influence the metal budgets and evolution of other, neighbouring galaxies. Future work can study these environmental effects, together with detailed mock observations to probe the signatures of high-redshift metals far beyond galaxies themselves, including the patchiness of their distribution.

\section*{Acknowledgements}
AK acknowledges useful inputs from Simon Glover, Aron Kordt and Shalini Kurinchi-Vendhan.
This work is co-funded by the European Union (ERC, COSMIC-KEY, 101087822, PI: Pillepich). DN acknowledges funding from the Deutsche Forschungsgemeinschaft (DFG) through an Emmy Noether Research Group (grant number NE 2441/1-1). This work is supported by the Deutsche Forschungsgemeinschaft (DFG, German Research Foundation) under Germany's Excellence Strategy EXC 2181/1 - 390900948 (the Heidelberg STRUCTURES Excellence Cluster). RSK acknowledges financial support from the ERC via Synergy Grant ``ECOGAL'' (project ID 855130) and via the MSCA DN ``StarTrails'' (project ID 101310338). In addition RSK is grateful for funding from DFG and ANR for project ``STARCLUSTERS'' (funding ID KL 1358/22-1). The team in Heidelberg thanks for the computing resources provided through bwHPC by the State of Baden-W\"{u}rttemberg and the DFG under grants INST 35/1597-1 FUGG and 455787709, and for access to the data storage infrastructure SDS@hd funded through grants INST 35/1803-1 FUGG and INST 35/1804-1 LAGG. The simulations have been partly run on compute time awarded under the CosmoGASSISM project on the HoreKa and HoreKa 2 supercomputers at the National High-Performance Computing Center NHR@KIT, funded by the Ministry of Science, Research and the Arts Baden-Württemberg, by the Federal Ministry of Education and Research, and the state governments participating in the National High-Performance Computing (NHR) joint funding program (Project ID p0024779, co-PI: Nelson/Smith). The authors acknowledge support by the High Performance and Cloud Computing Group at the Zentrum für Datenverarbeitung of the University of Tübingen, the state of Baden-Württemberg through bwHPC and the German Research Foundation (DFG) for funding under Project number 455787709 (bwForCluster BinAC 2). Additional simulations and analysis has used the Vera cluster of the Max Planck Institute for Astronomy (MPIA), as well as the Raven and Viper clusters, all operated by the Max Planck Computational Data Facility (MPCDF).

\textit{AI Disclosure:} AK used ChatGPT (OpenAI, GPT-6.2 Astra) and Anthropic’s Claude (Sonnet 5.5) to help write code (primarily for plotting), and to check the manuscript’s wording and grammar. AK reviewed and verified all AI-assisted contributions for correctness.

\section*{Data Availability}

Data related to this publication is available on request from the corresponding author. The simulations themselves will be publicly released in the future, with data access similar to the IllustrisTNG release \citep{Nelson-TNG-data}.

\bibliographystyle{mnras}
\bibliography{refs}

\appendix

\section{Contamination fractions} \label{app:Contam}

\begin{figure*}
  \centering
  \includegraphics[width=0.7\textwidth]{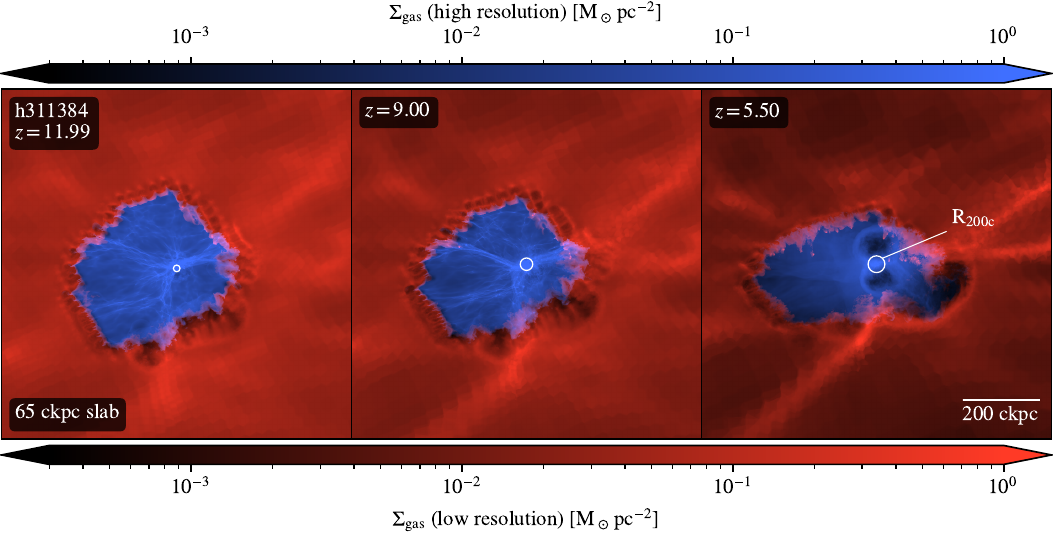}
  \caption{\textbf{Large--scale distribution of low--resolution gas about an example VESTRAL halo (311384).} We show the column density of low and high--resolution gas about halo 311384 in a 65~ckpc slab at $z=12$, 9 and 5.5. We also mark $\Rcrit$. At early times, the halo is surrounded by high resolution gas to many multiples of $\Rcrit$ in all directions. At later times, the boundary of the high resolution region is closer to the halo and is much closer in some directions than others.}
  \label{fig:h311384_contam}
\end{figure*}

\begin{figure*}
  \centering
  \includegraphics[width=0.7\textwidth]{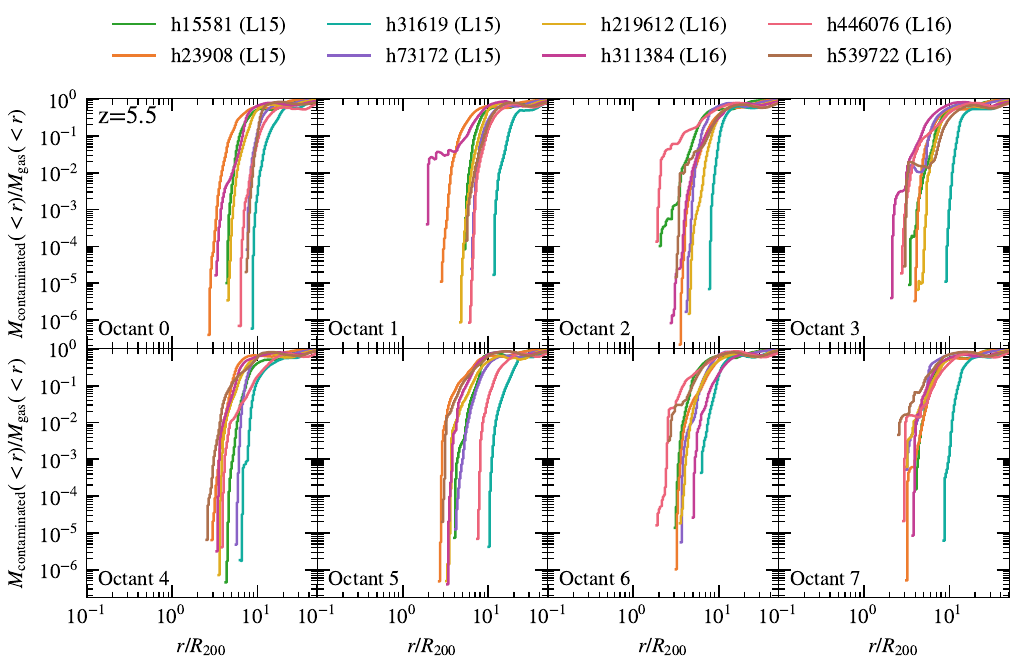}
  \caption{\textbf{Anisotropy of high-resolution Lagrangian regions at $z=5.5$.} The figure shows the cumulative fraction of mass in low-resolution i.e. `contaminated` gas, to the total gas mass, as a function of galactocentric distance. We include each galaxy of our sample at $z=5.5$ (different colors). In addition, each panel shows one of eight different octants of the sphere, i.e. different angular directions.}
  \label{fig:contam_anisotropy}
\end{figure*}

As noted in Section~\ref{sec:Contam}, care must be taken in a cosmological zoom-in simulation when analyzing gas at large distances from the target halo, as eventually low resolution gas will be encountered. In addition to the hydrodynamics of such gas being much less reliable than the high resolution region, in VESTRAL, we turn off all radiative cooling/heating processes (including the UV background) and chemistry in low resolution gas, to save computational expense. We therefore exclude all low resolution gas, identified with reference to a passive scalar injected in the initial conditions, from analysis.

Figure~\ref{fig:h311384_contam} shows gas on large scales around halo 311384 at three redshifts. We show gas column density maps within a slab of thickness 65 ckpc, distinguishing between high and low resolution gas. At $z=12$, it can be seen that the halo is surrounded by high resolution gas out to many multiples of $R_{200\mathrm{c}}$. However, by the end of the simulation at $z=5.5$, the boundary of the low resolution lies much closer. In addition, the shape of the high resolution region is highly aspherical i.e. low resolution gas is closer along the y-direction (in the image frame) than the x-direction, approaching $\sim2R_{200\mathrm{c}}$. Analysis on scales larger than the distance to the nearest low resolution cell is still possible, but with the following caveat: we exclude all low resolution gas from analysis, so the volume being analyzed extends further in x-direction (in this case) than the y-direction. This may impose some degree of bias on results, since the aspherical shape of the Lagrangian region is intrinsically linked to the aspherical distribution of mass in the IGM about the halo. For this reason, we identified the distance to the nearest low resolution gas cell in all relevant figures in the paper.

Having used halo 311384 as an illustration, we now generalise this point to all the simulations in our sample. Figure~\ref{fig:contam_anisotropy} shows profiles of the cumulative mass in `contaminated' i.e. low-resolution gas cells, normalized to the total. The radii at which lines first appear denotes the distance to the nearest low-resolution gas cell. Each of the eight panels shows a different octant of the sphere, i.e. these are radial profiles along different angular directions.

The most important takeaway for the VESTRAL zoom-in simulations as a whole is that, for all haloes and regardless of direction, gas inside $2 \Rcrit$ is free from contamination. This means that the galaxy and its parent halo, at the end of the simulation, are well resolved. Note that, by construction, these regions are much larger at earlier times (as shown in Fig.~\ref{fig:h311384_contam}), as they must include all mass that will accrete into the region around the target halo by the end of the simulation.

To summarise, this paper makes no analysis of low resolution (``contaminated'') regions of the simulation. Instead, we exclude such regions from analysis, with the caveat that the maximum distance we probe varies in different directions about the halo.
 
\label{lastpage}
\end{document}